\documentclass[prb,twocolumn,amsmath,amssymb,floatfix]{revtex4-2}
\usepackage{graphicx}
\usepackage{bm}

\usepackage[colorlinks=true,linkcolor=blue,citecolor=blue,urlcolor=blue]{hyperref}
\newcommand{\up}{\ensuremath{\uparrow}}
\newcommand{\dn}{\ensuremath{\downarrow}}
\newcommand{\muB}{\,\mu_\mathrm{B}}
\newcommand{\EF}{E_\mathrm{F}}

\begin{document}

\title{Fermiology of rare-earth metals and the correction of conduction-band energies from atomic spectroscopy}

\author{V. P. Antropov}
\affiliation{Ames National Laboratory, U.S. Department of Energy, Ames, Iowa 50011, USA}

\date{\today}

\begin{abstract}
We calculated the de Haas--van Alphen (dHvA) frequencies of Sc, Y, Pr, and all rare-earth metals from Gd to Lu and compared them with the available experimental data. We used the same electronic structure approach for all eleven metals to systematically compare their Fermi surfaces. For Y, Lu, and ferromagnetic Gd, we found a correction to the relative positions of the $d$ and $sp$ bands from the LDA error in the free-atom $d^1s^2\to s^2p^1$ excitation energy. Without fitting the dHvA data, this correction reduces the frequency errors nearly as much as the best fit for each metal. In Gd, raising the $d$ states shrinks the inner majority hole section and enlarges the outer one, bringing both closer to experiment. The opposite changes reflect the greater $d$ character of the outer band. For a field along $[2\bar1\bar1 0]$ strong enough to align the $4f$ moments, we predict that the dHvA frequency of the minority-spin orbit through M increases monotonically from Dy through Ho and Er to Tm.
\end{abstract}

\maketitle

\section{Introduction}\label{sec:intro}

The de Haas--van Alphen (dHvA) effect measures extremal Fermi-surface areas to a fraction of a percent and gives the cyclotron masses of the same orbits. Among the hcp rare earths, dHvA frequencies have been measured in nonmagnetic Y~\cite{young74,mattocks78} and Lu~\cite{hoekstra71,johanson82,johanson84}, in ferromagnetic Gd~\cite{young73,schirber76,mattocks77,schirber77}, and in Tb~\cite{mattocks77tb,young82tb}; Young reviewed the early work~\cite{young79}. Measurements are also available for hcp Sc~\cite{schirber83}, for dhcp Pr~\cite{irvine78,wulff88}, and for divalent hcp Yb~\cite{tanuma67,tanuma70,slavin74,schirber81}. For Gd, Schirber \textit{et al.} also measured the pressure derivatives of eight cross sections~\cite{schirber77}. We know of no corresponding dHvA measurements on elemental Dy, Ho, Er, or Tm.

In heavy rare earths, conduction electrons mediate the exchange between localized $4f$ moments. The nearly parallel sheets of the Fermi surface known as the “webbing” have long been associated with helical and conical magnetic order~\cite{williams68,liu71,dugdale97,fretwell99,dobrich10}. Their separation sets a characteristic wave vector for the conduction-electron response.

In ferromagnetic Gd several effects can change the calculated dHvA frequencies. The exchange field of the $4f$ shell splits the conduction bands. Hybridization with unoccupied $4f$ states can further displace individual minority bands near the Fermi energy. An error in the relative energies of the $d$ and $sp$ states can also change the extremal areas. A comparison with Y and Lu helps separate these effects. Both metals have Fermi-surface sheets closely related to those of Gd, but Y has no $4f$ electrons and Lu has a filled $4f$ shell. Neither has the exchange splitting of ferromagnetic Gd.

Early augmented-plane-wave (APW) calculations identified the principal sheets of the Fermi surface in Gd~\cite{dimmock64}, Y~\cite{loucks66}, and Sc~\cite{fleming68}. Keeton and Loucks calculated relativistic APW bands for the heavy rare earths~\cite{keeton68}. Harmon and Freeman included the exchange splitting of the conduction bands in Gd~\cite{harmon74}, and Jepsen and Andersen used the relativistic APW method with Slater exchange for hcp Yb~\cite{jepsen71}.

The angular dependence of the dHvA frequencies showed where the calculated surfaces differed from experiment. To fit the Y data, Mattocks and Young (MY78) increased the radius of the central hole column (the “trunk”) in Loucks' calculation by 11--18\% and reduced the thickness of the webbing by 17--25\%~\cite{mattocks78}. In Gd, Schirber \textit{et al.} corrected the original frequencies~\cite{young73} for an error in the saturation magnetization~\cite{schirber76}. Mattocks and Young (MY77) fitted the Gd data by splitting the nonmagnetic bands of Keeton and Loucks. The exchange splitting required by the fit varied from 0.060 to 0.070~Ry across the Brillouin zone~\cite{mattocks77}.

Self-consistent calculations in the local spin-density approximation (LSDA)~\cite{kohn65} allowed direct calculation of the exchange splitting. In Gd, Harmon obtained agreement for the main majority orbits only after raising the Fermi energy slightly~\cite{harmon79}. The calculated minority surface proved particularly sensitive to the treatment of the $4f$ shell. In calculations with itinerant $4f$ states, the unoccupied minority $4f$ bands lie about 0.5~eV above $\EF$. Their hybridization with the $5d$ bands increases the density of states at $\EF$~\cite{singh91,ahuja94}. Singh argued that this hybridization is needed to account for the small orbits~\cite{singh91}. Temmerman and Sterne included spin--orbit coupling and obtained two majority hole sheets close to those deduced by MY77. The minority sheet differed in topology and changed when the unoccupied $4f$ levels, initially 0.3~eV above $\EF$, were displaced by only 0.1~eV~\cite{temmerman90}.

Ahuja \textit{et al.} kept the $4f$ shell in the core with Hund's-rule spin occupations and included its radial spin density in the self-consistent LSDA~\cite{ahuja94}. This treatment retains the exchange field of the $4f$ shell while excluding $4f$--$5d$ hybridization. They compared their linear muffin-tin orbital calculations for Gd and Tb with experiment by determining the shift of $\EF$ required for each orbit. The shifts reached 16~mRy (0.22~eV). They associated the small orbits of Gd with shifts of 2--5~mRy. Even with spin--orbit coupling, the central majority section of Gd was 34\% too large. They had only one measured Tb frequency.

Kurz \textit{et al.} showed that in LSDA and in the generalized-gradient approximation (GGA) the band 4$f$ states of Gd give the wrong magnetic ground state, and that a 4$f$ core or a Hubbard $U$ on the 4$f$ shell restores the ferromagnetic ground state~\cite{kurz02}. Further DFT$+U$ calculations for Gd~\cite{petersen06} followed the earlier use of LSDA$+U$ for valence $4f$ states by Harmon \textit{et al.}~\cite{harmon95}. Quasiparticle self-consistent $GW$ (QSGW) requires no $U$~\cite{vanschilfgaarde06,kotani07}. Chantis \textit{et al.} compared QSGW frequencies for Gd with experiment~\cite{chantis07}. For Fe, QSGW reproduces the cyclotron data~\cite{sponza17}.

Here we compare the dHvA frequencies of Y, Lu, and Gd calculated in the same approximation. We retain the spin density of the frozen $4f$ shell in the exchange--correlation energy of Gd and the heavier magnetic metals. The two central majority hole sections of Gd provide a direct test of the relative band positions. A rigid displacement of the majority bands changes both areas in the same direction. Because the two bands differ in $d$ character, raising the $d$ states relative to the $sp$ states can change the areas in opposite directions.

We calculate how each extremal area varies with a potential $\alpha$ on the $d$ orbitals, keeping the electron count fixed. To test whether atomic spectroscopy can predict the correction independently of the dHvA data, we repeat the calculations with $\alpha$ obtained from the LDA error in the free-atom $d\to p$ excitation energy (Sec.~\ref{sec:atom}). We examine how the same potential affects the orbits in Sc, Tb, Yb, and Pr and predict the dHvA frequencies of Dy, Ho, Er, and Tm for fields strong enough to align the moments.

\section{Method}\label{sec:method}

\subsection{Pseudopotentials with a frozen $4f$ shell}

We used ultrasoft pseudopotentials~\cite{vanderbilt90} and the in-house pseudopotential program VISL~\cite{visl}. The pseudopotentials were generated in the LDA of Perdew and Zunger~\cite{ca80,pz81} with two projectors in each of the $s$, $p$, and $d$ channels and a nonlinear core correction~\cite{louie82} with a radius 0.8~bohr.

For Y, Lu, Gd, and Tb the valence contains the semicore $s$ and $p$ shells and three conduction electrons: 4$s^2$4$p^6$4$d^1$5$s^2$ in Y, 5$s^2$5$p^6$5$d^1$6$s^2$ in Lu, Gd, and Tb. The 4$f$ shell is in the core: $4f^{14}$ in Lu, $4f^7$ in Gd, and $4f^8$ in Tb. Table~\ref{tab:pp} lists the cutoff radii and the frozen-core errors of the atomic excitation energies. Using the Gd cutoff radii for Y and Lu made the pseudized valence charge negative. We used smaller radii for these two metals. Fully relativistic versions with the same radii and reference energies were generated for the spin--orbit calculations.

For divalent Yb we used the Lu radii, a $4f^{14}$ core, and the reference configuration 5$d^{0.5}$6$s^{1.5}$. For Pr we used the Gd radii, a nonmagnetic $4f^2$ core, and the reference configuration 5$d^1$6$s^2$. We generated scalar-relativistic and fully relativistic potentials for both metals.

For Sc (3$s^2$3$p^6$3$d^1$4$s^2$ in the valence) the matching conditions used for Y give a negative pseudized charge for all radii tried; matching the augmentation functions at 0.8~bohr removes this problem. Wave-function and charge-density cutoffs of 50 and 600~Ry converge the Sc 3$d$ level to 1~mRy.

For Gd, Tb, Dy, Ho, Er, and Tm we retain the radial $4f$ spin density of the spin-polarized all-electron atom,
\begin{equation}
m_c(r)=\frac{N_\uparrow u_{4f\uparrow}^2(r)-N_\downarrow u_{4f\downarrow}^2(r)}{4\pi r^2},
\label{eq:mc}
\end{equation}
where $N_\uparrow$ and $N_\downarrow$ are the spin occupations of the $4f$ shell and $u_{4f\sigma}(r)$ is the radial function for spin $\sigma$. We use $(N_\uparrow,N_\downarrow)=(7,0)$ for Gd, $(7,1)$ for Tb, and $(7,2)$, $(7,3)$, $(7,4)$, $(7,5)$ for Dy, Ho, Er, and Tm (Sec.~\ref{sec:dytm}). The core spin moment, $(N_\uparrow-N_\downarrow)\muB$, is $7\muB$ in Gd and $6\muB$ in Tb. Inside $r_c=0.8$~bohr we replace $m_c(r)$ by $c_0+c_2r^2+c_4r^4+c_6r^6$, with the coefficients fixed by continuity of the function and its first two derivatives at $r_c$ and by conservation of the integral over $r<r_c$. For Tb the minority 4$f$ function $u_{4f\downarrow}$ is taken from the atom with all spins reversed, which has the same total energy.

In the solid the exchange--correlation energy is evaluated with the total charge and magnetization,
\begin{equation}
E_{xc}=\int \varepsilon_{xc}\big(n_v+\tilde n_c,\,|\mathbf m_v+\mathbf m_c|\big)\,(n_v+\tilde n_c)\,d^3r ,
\label{eq:exc}
\end{equation}
where $n_v$ and $\mathbf m_v$ are the valence charge and magnetization, $\tilde n_c$ the pseudized core charge, and
\begin{equation}
\mathbf m_c(\mathbf r)=\sum_{s}\hat{\mathbf e}_s\sum_{\bm\tau\in s} m_{c}(|\mathbf r-\bm\tau|)
\label{eq:nc}
\end{equation}
is the core magnetization. The unit vector $\hat{\mathbf e}_s$ fixes the spin direction for species $s$, and $\bm\tau$ runs over its sites. In both collinear and noncollinear calculations the nonlinear core correction includes the fixed densities $\tilde n_c$ and $\mathbf m_c$. Only $n_v$ and $\mathbf m_v$ vary during self-consistency.

The 4$f$-induced exchange splittings of the 5$s$, 5$p$, 5$d$, and 6$s$ levels of the Gd atom agree with the all-electron splittings to within 2\%. In solid Gd the calculated conduction-electron moment vanishes when we omit $m_c$, indicating that the $4f$ spin induces the entire moment of the conduction electrons in this model.

\begin{table*}[tbp]
\caption{Pseudopotentials and lattices. $r_c$: norm-conserving/ultrasoft cutoff radii (bohr) of the $s$, $p$, and $d$ channels; $\Delta E$: largest frozen-core error of the atomic excitation energies (mRy); $a$, $c$: room-temperature lattice parameters~\cite{spedding56}, for hcp Yb from Ref.~\cite{kayser71}; Pr is dhcp with four atoms per cell; $m_v$: LDA spin moment of the conduction electrons per atom.}
\label{tab:pp}
\begin{ruledtabular}
\begin{tabular}{lccccccc}
 & 4$f$ core & $r_c^s$ & $r_c^p$ & $r_c^d$ & $\Delta E$ & $a$, $c$ (\AA) & $m_v$ ($\mu_\mathrm{B}$) \\
\hline
Y  & --- & 1.1/1.4 & 1.2/1.6 & 1.5/1.9 & 0.03 & 3.6474, 5.7306 & 0 \\
Lu & $4f^{14}$ & 1.1/1.4 & 1.2/1.6 & 1.5/1.9 & 0.09 & 3.5031, 5.5509 & 0 \\
Gd & $4f^{7}$, $7\muB$ & 1.3/1.6 & 1.4/1.8 & 1.6/2.0 & 0.10 & 3.6336, 5.7810 & 0.751 \\
Tb & $4f^{8}$, $6\muB$ & 1.3/1.6 & 1.4/1.7 & 1.6/2.0 & 0.04 & 3.6010, 5.6936 & 0.68 \\
Yb & $4f^{14}$ & 1.1/1.4 & 1.2/1.6 & 1.5/1.9 & 0.01 & 3.8799, 6.3859 & 0 \\
Sc & --- & 1.0/1.4 & 1.0/1.6 & 1.1/1.8 & 0.34 & 3.3088, 5.2680 & 0 \\
Pr & $4f^{2}$ & 1.3/1.6 & 1.4/1.8 & 1.6/2.0 & 0.02 & 3.6721, 11.8326 & 0 \\
Dy & $4f^{9}$, $5\muB$ & 1.1/1.4 & 1.2/1.6 & 1.5/1.9 & 0.06 & 3.5903, 5.6475 & 0.61 \\
Ho & $4f^{10}$, $4\muB$ & 1.1/1.4 & 1.2/1.6 & 1.5/1.9 & 0.06 & 3.5773, 5.6158 & 0.52 \\
Er & $4f^{11}$, $3\muB$ & 1.1/1.4 & 1.2/1.6 & 1.5/1.9 & 0.06 & 3.5588, 5.5874 & 0.41 \\
Tm & $4f^{12}$, $2\muB$ & 1.1/1.4 & 1.2/1.6 & 1.5/1.9 & 0.07 & 3.5375, 5.5546 & 0.23 \\
\end{tabular}
\end{ruledtabular}
\end{table*}

\subsection{Band structure and the potential on the $d$ states}\label{sec:alpha}

Except for Sc, the calculations use cutoffs of 40~Ry (wave functions) and 480~Ry (density). We use the room-temperature lattice parameters in Table~\ref{tab:pp}. For the hcp metals, we use a $\Gamma$-centered $22\times22\times12$ mesh with the optimized tetrahedron method~\cite{kawamura14} for self-consistency. With the potential fixed, we calculate the bands on a $36\times36\times20$ mesh (1397 irreducible points) and unfold them to the full zone. We determine $\EF$ on the same mesh. For the small pockets of hcp Yb (Sec.~\ref{sec:yb}) the non-self-consistent step was repeated on a $54\times54\times30$ mesh (4336 irreducible points), where $\EF$ is fixed by the electron count of the interpolated bands. For dhcp Pr, with four atoms per cell, the self-consistent and band meshes are $20\times20\times6$ and $32\times32\times10$, respectively.

We include spin--orbit coupling~\cite{dalcorso05} self-consistently using fully relativistic pseudopotentials in the noncollinear formalism for nonmagnetic Sc, Y, Lu, and Yb, for Pr, and for Gd with $\mathbf M\parallel[0001]$. For Tb (with $\mathbf M\parallel[10\bar10]$ and $\mathbf M\parallel[2\bar1\bar1 0]$) and for the analysis of magnetic breakdown in Gd, spin--orbit coupling is added in one step: the converged collinear density is rotated to the magnetization axis and the Hamiltonian with spin--orbit coupling is diagonalized once on the fine mesh.

For Gd under pressure (Sec.~\ref{sec:gdp}) and hcp Yb at 2 and 4~kbar the lattice is compressed with the measured compressibilities~\cite{schirber77,slavin74}.

To test the position of the $d$ bands, a constant potential $\alpha$ is applied to the $d$ states of every atom $I$,
\begin{equation}
\hat V_\alpha=\alpha\sum_{I,m}\hat S|\tilde\phi^I_{2m}\rangle\langle\tilde\phi^I_{2m}|\hat S,
\label{eq:alpha}
\end{equation}
\begin{equation}
E=E_{\mathrm{LDA}}+\alpha\sum_{I\sigma}\mathrm{Tr}\,\mathbf n^{I\sigma},
\label{eq:alpha2}
\end{equation}
where $\hat S$ is the ultrasoft overlap operator and $\tilde\phi^I_{2m}$ are L\"owdin-orthogonalized~\cite{lowdin50} atomic 3$d$ (Sc), 4$d$ (Y), or 5$d$ (Lu, Gd through Tm, Yb, and Pr) orbitals. The matrices $\mathbf n^{I\sigma}$ give their occupations for spin $\sigma$. We use the perturbing potential of the linear-response calculation of Hubbard $U$~\cite{cococcioni05,timrov20}, with $U=0.001$~eV.

At fixed density the first-order shift of an isolated band is $\alpha w^d_{n\mathbf k}$, where $w^d_{n\mathbf k}$ is its projected $d$ weight. Each finite-$\alpha$ calculation starts from the converged zero-shift potential. Self-consistency changes the Hartree and exchange--correlation potentials, and the chemical potential adjusts to conserve charge. The shift relative to $\EF$ can thus have either sign and can be much smaller than $\alpha$.

\subsection{Extremal orbits}\label{sec:orbits}

The band energies are interpolated with periodic cubic B-splines. We sample planes perpendicular to the field direction $\hat{\mathbf n}$ at intervals of 0.008~\AA$^{-1}$ along the field. In each plane we trace the $E=\EF$ contours on a 0.008--0.012~\AA$^{-1}$ mesh. We match contours in adjacent planes by their centroids and areas. We locate interior extrema of the cross-sectional area $A(k_\parallel)$ by fitting a parabola, where $k_\parallel$ is the component of $\mathbf k$ along the field. The extremal area $A_{\mathrm{ext}}$ and its energy derivative determine the frequency and band cyclotron mass~\cite{onsager52,shoenberg84},
\begin{equation}
F=\frac{\hbar}{2\pi e}A_{\mathrm{ext}},\qquad
m_b=\frac{\hbar^2}{2\pi}\frac{\partial A_{\mathrm{ext}}}{\partial E},
\label{eq:onsager}
\end{equation}
where $e$ is the magnitude of the electron charge. We evaluate $\partial A/\partial E$ from the areas at $\EF\pm0.01$~eV. For pockets only 10~meV deep this interval limits the accuracy of the band mass. The measured mass $m^*$ also includes the many-body enhancement for that orbit. We convert areas reported in atomic units using 1~bohr$^{-2}$ = 37.41~kT.

We tested the orbit search of Ref.~\cite{rourke12} on a free-electron sphere interpolated from the same mesh. The areas agree with the exact values to 0.04\% and the masses to 0.1--2\%. This test does not cover narrow necks or avoided crossings. The band mesh limits the resolution of small pockets (Appendix~\ref{app:checks}), and we treat frequencies below 0.02~kT as tentative.

Without spin--orbit coupling the hcp bands are pairwise degenerate on the AHL face. Orbits can then be followed either within one band (band-index scheme, no magnetic breakdown) or across the face in a double zone,
\begin{equation}
E_{\mathrm{dz}}(k_z)=\begin{cases} E_n(k_z), & |k_z|\le \pi/c,\\ E_{n+1}(k_z\mp2\pi/c), & \pi/c<|k_z|\le 2\pi/c ,\end{cases}
\label{eq:dz}
\end{equation}
which corresponds to complete breakdown. Where spin--orbit coupling opens a gap $E_g$ on the face, the breakdown probability is $P=\exp(-B_0/B)$ with~\cite{cohen61,blount62}
\begin{equation}
B_0=\frac{\pi E_g^2}{2\hbar e\,|(\mathbf v_1\times\mathbf v_2)\cdot\hat{\mathbf B}|}.
\label{eq:mb}
\end{equation}
Here $\mathbf v_1$ and $\mathbf v_2$ are the band velocities at the crossing before the gap opens, and $\hat{\mathbf B}$ is the direction of the magnetic field.

MY78 and Johanson \textit{et al.} found no evidence of breakdown across the AHL face in Y and Lu, respectively~\cite{mattocks78,johanson84}. For both metals we follow the band index in the spin--orbit calculations. We count zones as in the experimental papers, excluding the semicore bands: in Y and Lu, the conduction bands crossing $\EF$ are zones 3 and 4; in Gd, 3\up{} denotes the third majority zone.

We compare calculated and measured frequencies using the root-mean-square (rms) relative error
\begin{equation}
\sigma=\Big[\frac1N\sum_{b=1}^{N}\Big(\frac{F_b-F_b^{\mathrm{exp}}}{F_b^{\mathrm{exp}}}\Big)^2\Big]^{1/2}
\label{eq:rms}
\end{equation}
over the $N$ identified orbits of each metal. We report the disappearance of a branch separately. The tables give the magnitudes of the cyclotron masses in units of $m_e$. In converting frequency differences to energies, we keep the sign of $\partial A/\partial E$ in Eq.~(\ref{eq:onsager}). We define $\delta>0$ as a downward displacement of the band relative to $\EF$. For a small displacement the frequency changes at the rate
\begin{equation}
\frac{\partial F}{\partial \delta}=\frac{m_b}{\hbar e}=8.64\,\frac{m_b}{m_e}\ \mathrm{kT/eV},
\label{eq:dFdE}
\end{equation}
where $m_b<0$ for a hole orbit. This linear estimate applies only as long as the section keeps its topology.

\section{Yttrium}

\begin{figure*}[tbp]
\includegraphics[width=\textwidth]{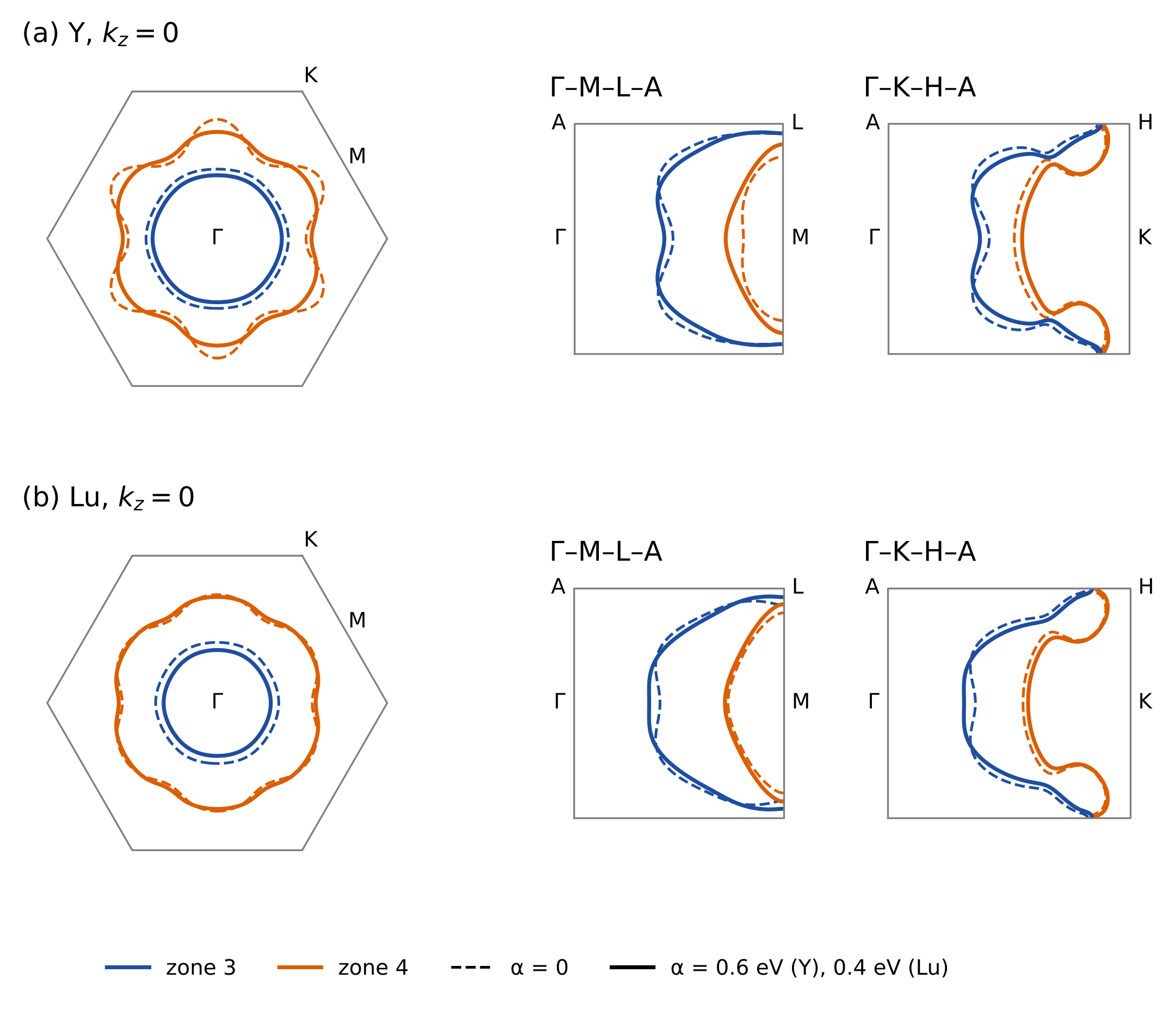}
\caption{Fermi contours of (a) Y and (b) Lu with spin--orbit coupling in the $k_z=0$, $\Gamma$--M--L--A, and $\Gamma$--K--H--A planes. Blue denotes zone 3 and orange zone 4. Dashed curves show unshifted LDA and solid curves show $\alpha=0.6$~eV for Y and 0.4~eV for Lu. Each contour is drawn at the Fermi energy of its calculation.}
\label{fig:ylusec}
\end{figure*}

Y and Lu have the same Fermi surface topology (Fig.~\ref{fig:ylusec}). Two bands, zones 3 and 4 in the MY78 notation, cross $\EF$, and both metals are compensated: zone 3 lacks 0.59--0.65 electrons per cell (for both spins), and zone 4 holds the same number. The zone-3 surface encloses a column of holes along $\Gamma$--A, the ``trunk'', from which thin sheets, the ``webbing'', reach out toward L and H near the AHL face. The zone-4 surface encloses a large hole region around $\Gamma$ with a sixfold corrugated section at $k_z=0$; its occupied part forms electron sections around M and small pockets near H. The dHvA orbits of MY78 (Table~\ref{tab:y}) are the central sections of the trunk ($\alpha$, $\beta$), the small pockets at H ($\delta_1$--$\delta_3$), large sections around M ($\zeta$, $\eta$), sections of the zone-3 webbing ($\kappa'$, $\varepsilon_m$, $\varepsilon_2$), and the zone-4 section around L ($\varepsilon_3$).

\begin{table*}[tbp]
\caption{dHvA frequencies of Y in kT. The calculations include spin--orbit coupling and a potential $\alpha$ (eV) on the Y 4$d$ states. The branch labels, field directions, measured frequencies $F_{\mathrm{exp}}$, and cyclotron masses $m^*$ follow Table~1 of MY78~\cite{mattocks78}. Parentheses give percentage deviations from experiment. A dash indicates that the orbit search found no corresponding section. The band masses $m_b$ are for $\alpha=0.6$~eV. Both masses are in units of $m_e$.}
\label{tab:y}
\begin{ruledtabular}
\begin{tabular}{lcccccccccc}
branch & zone & $\mathbf B$ & $F_{\mathrm{exp}}$ & $m^*$ & $\alpha=0$ & 0.4 & 0.5 & 0.6 & 0.7 & $m_b$ \\
\hline
A ($\alpha$) & 3 & [0001] & 5.65 & 2.4 & 7.439 (+32) & 6.705 (+19) & 6.450 (+14) & 6.155 (+9) & 5.813 (+3) & 1.88 \\
B ($\beta$) & 3 & [0001] & 4.89 & 2.7 & 5.267 (+8) & 5.290 (+8) & 5.267 (+8) & 5.224 (+7) & 5.150 (+5) & 1.75 \\
D1 ($\delta_1$) & 4 & [0001] & 0.322 & 0.39 & 0.440 (+37) & 0.384 (+19) & 0.369 (+15) & 0.354 (+10) & 0.338 (+5) & 0.23 \\
D2 ($\delta_2$) & 4 & [0001] & 0.398 & 0.39 & 0.495 (+24) & 0.434 (+9) & 0.419 (+5) & 0.404 (+2) & 0.388 (-2) & 0.34 \\
D3 ($\delta_3$) & 3 & [0001] & 0.466 & 0.53 & 0.606 (+30) & 0.542 (+16) & 0.525 (+13) & 0.508 (+9) & 0.489 (+5) & 0.37 \\
Z ($\zeta$) & 3 & [2$\bar1\bar1$0] & 10.4 &  & 11.127 (+7) & 10.964 (+5) & 10.939 (+5) & 10.921 (+5) & 10.914 (+5) & 2.53 \\
T ($\kappa'$) & 3 & [2$\bar1\bar1$0] & 4.07 & 3.9 & 2.783 (-32) & 3.167 (-22) & 3.262 (-20) & 3.349 (-18) & --- & 2.45 \\
N ($\eta$) & 4 & [2$\bar1\bar1$0] & 3.62 & 1.6 & 2.632 (-27) & 3.283 (-9) & 3.429 (-5) & 3.583 (-1) & 3.748 (+4) & 1.64 \\
E1 ($\varepsilon_m$) & 3 & [10$\bar1$0] & 1.75 & 2.4 & --- & 1.368 (-22) & --- & 1.377 (-21) & 1.365 (-22) & 1.39 \\
E2 ($\varepsilon_2$) & 3 & [10$\bar1$0] & 2.15 & 2.4 & 1.512 (-30) & 1.698 (-21) & 1.706 (-21) & 1.687 (-22) & 1.632 (-24) & 1.52 \\
E3 ($\varepsilon_3$) & 4 & [10$\bar1$0] & 2.85 & 2.4 & 3.210 (+13) & 2.804 (-2) & 2.681 (-6) & 2.549 (-11) & 2.407 (-16) & 1.51 \\
\hline
$\sigma$ (9 branches)\footnotemark[1] & & & & & 25.3 & 13.7 & 11.5 & 10.1 & 10.3 & \\
\end{tabular}
\end{ruledtabular}
\footnotetext[1]{Over the nine branches found at every $\alpha$ (all except E1 and T).}
\end{table*}

Every branch except $\varepsilon_m$ has a counterpart in the LDA (Table~\ref{tab:y}), in the zone and at the position assigned by MY78. The rms frequency error is 25\% for the nine branches present at every sampled potential. The trunk section $\alpha$ is 32\% too large, the H pockets $\delta_1$--$\delta_3$ are 24--37\% too large, and the M-centered $\eta$ and the webbing orbits $\kappa'$ and $\varepsilon_2$ are 27--32\% too small.

\begin{figure*}[tbp]
\includegraphics[width=\textwidth]{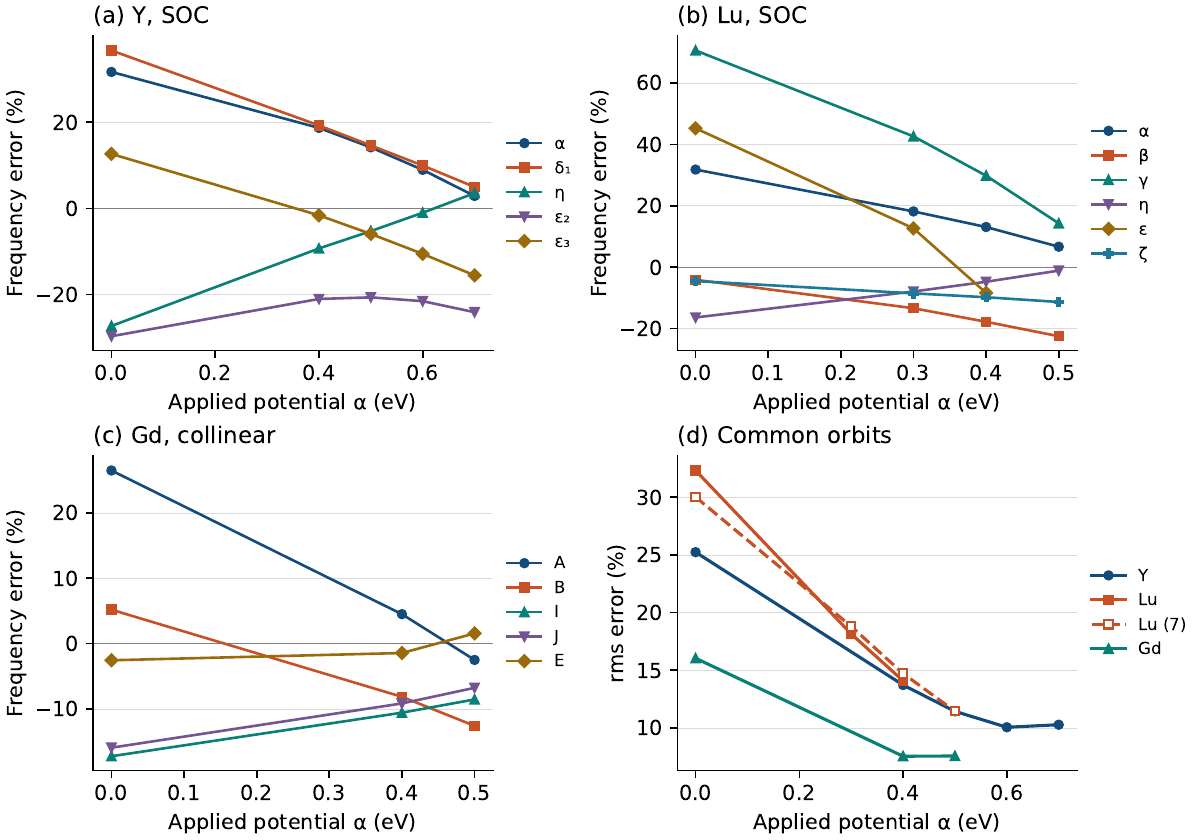}
\caption{Relative frequency errors for selected orbits of (a) Y and (b) Lu with spin--orbit coupling and (c) Gd in collinear LDA. Positive errors indicate that the calculated area is too large. The symbol $\alpha$ on the horizontal axis denotes the applied $d$ potential, while $\alpha$ in the legends of (a) and (b) labels an orbit. (d) The rms error includes nine branches of Y, eight of Lu, and five of Gd. The solid Lu curve (eight orbits) ends at the last sampled potential for which the L orbit $\varepsilon$ survives. The dashed Lu curve (seven orbits) omits $\varepsilon$ at every potential.}
\label{fig:alpha}
\end{figure*}

Raising the 4$d$ states shrinks the trunk and the H pockets (Fig.~\ref{fig:alpha}). As the potential increases from 0 to 0.6~eV, the trunk orbit frequency $\alpha$ falls from 7.44 to 6.16~kT. The M section $\eta$ grows to within 1\% of experiment. At 0.6~eV $\EF$ rises by 0.45~eV and all eleven branches are present. The rms error is 10.1\% for the nine branches found at every potential and 12.4\% for all eleven.

At 0.7~eV the zone-3 section on A--H that carries $\kappa'$ disappears for all field directions from 70$^\circ$ to 90$^\circ$ in the (10$\bar1$0) plane. Since $\kappa'$ is observed, $\alpha\approx0.6$~eV is the largest sampled shift compatible with the measured topology, and it is also where $\sigma$ is smallest.

The shallow $\varepsilon_m$ minimum on A--L, next to the $\varepsilon_2$ maximum, has nearly the same frequency at 0.4 and 0.6~eV (1.37--1.38~kT). Its absence at 0.5~eV reflects the limited resolution of the orbit search. The sheet retains its topology.

Near the optimum, the calculated $\beta$ and $\zeta$ frequencies remain 5--8\% and 5--7\% too high, respectively. The webbing frequencies remain too low. The deficit is 18--22\% for $\kappa'$ at $\alpha\ge0.4$~eV and 21--24\% for $\varepsilon_m$ and $\varepsilon_2$. By contrast, the error for the zone-4 L section $\varepsilon_3$ falls from $+13\%$ at $\alpha=0$ to $-16\%$ at 0.7~eV, passing through zero near 0.35~eV.

MY78 found the opposite deviations with Loucks' APW surface, whose trunk was too small and whose webbing was too thick~\cite{mattocks78}; at $\alpha=0.6$~eV our trunk is slightly too large ($\alpha$ $+9\%$, $\beta$ $+7\%$, i.e., 3--4\% in radius).

\label{sec:yfp}To test whether the Y pseudopotential accounts for the excess trunk area, we repeated the unshifted calculation with the all-electron full-potential APW plus local-orbital method in Elk 10.4.9~\cite{elkcode}. At the same lattice parameters and in the same scalar-relativistic Perdew--Zunger LDA, Elk and VISL agree within 4~T for both trunk orbits with $\mathbf B\parallel[0001]$ (Appendix~\ref{app:checks}). Both overestimate the frequency of $\alpha$ by about 1.8~kT.

Positron annihilation gives an independent measure of the webbing thickness, a caliper of $(0.55\pm0.02)\pi/c$ in pure Y~\cite{dugdale97,fretwell99}. For comparison, we followed the zone-3 crossings on either side of the AHL face in the M--K--H--L plane. For an in-plane point $\mathrm M+u(\mathrm K-\mathrm M)$ the separation of the two crossings is $2(\pi/c-k_z)$, where $0<k_z<\pi/c$. Near $u=0.59$ this separation has a broad maximum of about $0.41\pi/c$ in both scalar-relativistic calculations. The smaller separation is consistent with the underestimate of the webbing areas in the dHvA calculation. This comparison is restricted to this cut and does not determine the maximum magnetic susceptibility.

At $\alpha=0.6$~eV the ratio of measured to band mass, $m^*/m_b$, lies between 0.98 ($\eta$) and 1.72 ($\varepsilon_m$), with a mean of 1.45 over the ten orbits with measured masses. MY78 estimated an electron--phonon enhancement $1+\lambda_{ep}=1.74$ from the electronic specific heat~\cite{mattocks78}.

\section{Lutetium}

\begin{table*}[tbp]
\caption{dHvA frequencies of Lu in kT, with percentage deviations from the measurements of Johanson \textit{et al.}~\cite{johanson84} in parentheses. The table gives the zone, orbit center, field direction, and measured mass $m^*$ in units of $m_e$. The first two calculations use scalar-relativistic LDA with $\alpha=0$ and 0.5~eV on the Lu 5$d$ states. The last four include self-consistent spin--orbit coupling (SOC). All potentials are in eV.}
\label{tab:lu}
\begin{ruledtabular}
\begin{tabular}{lcccccccccc}
orbit & zone, center & $\mathbf B$ & $F_{\mathrm{exp}}$ & $m^*$ & LDA & $\alpha=0.5$ & SOC & SOC, 0.3 & SOC, 0.4 & SOC, 0.5 \\
\hline
$\alpha$ & 4, H--K & [0001] & 0.374 & 0.42 & 0.588 (+57) & 0.492 (+32) & 0.493 (+32) & 0.442 (+18) & 0.423 (+13) & 0.399 (+7) \\
$\beta$ & 4, H & 15$^\circ$\footnotemark[1] & 0.636 & 0.9 & 0.746 (+17) & 0.659 (+4) & 0.610 (-4) & 0.551 (-13) & 0.523 (-18) & 0.493 (-23) \\
$\gamma$ & 3, $\Gamma$ & [0001] & 3.554 &  & 6.255 (+76) & 3.952 (+11) & 6.064 (+71) & 5.069 (+43) & 4.614 (+30) & 4.062 (+14) \\
$\delta$ & 4, $\Gamma$ & [0001] & 16.834 &  & 16.720 (-1) & 17.003 (+1) & 17.123 (+2) & 17.274 (+3) & 17.390 (+3) & 17.554 (+4) \\
$\eta$ & 4, M & [2$\bar1\bar1$0] & 4.265 & 3 & 3.656 (-14) & 4.359 (+2) & 3.567 (-16) & 3.928 (-8) & 4.063 (-5) & 4.218 (-1) \\
$\theta$ & 3, M & [2$\bar1\bar1$0] & 11.223 &  & 11.383 (+1) & 11.480 (+2) & 11.443 (+2) & 11.526 (+3) & 11.587 (+3) & 11.673 (+4) \\
$\varepsilon$ & 3, L & [10$\bar1$0] & 1.122 & 1.7 & 2.089 (+86) & 1.281 (+14) & 1.630 (+45) & 1.264 (+13) & 1.028 (-8) & ---\footnotemark[2] \\
$\zeta$ & 4, L & [10$\bar1$0] & 3.180 & 2.6 & 2.579 (-19) & 2.402 (-24) & 3.037 (-4) & 2.909 (-9) & 2.869 (-10) & 2.820 (-11) \\
\hline
$\sigma$ (\%) & & & & & 46.5 & 15.6 & 32.3 & 18.2 & 14.1 & --- \\
\end{tabular}
\end{ruledtabular}
\footnotetext[1]{15$^\circ$ from [0001] toward [10$\bar1$0], where Johanson \textit{et al.} give $\beta$ and the mass of $\alpha$.}
\footnotetext[2]{No L-centered section remains; the 0.311~kT section on H--L belongs to a different orbit.}
\end{table*}

Table~\ref{tab:lu} compares the eight orbits of Johanson \textit{et al.}~\cite{johanson84}. The two large orbits, the zone-4 hole section $\delta$ at $\Gamma$ and the zone-3 section $\theta$ at M, agree within 4\% in every calculation. In scalar-relativistic LDA the zone-3 trunk $\gamma$ is 76\% too large, the zone-3 L section $\varepsilon$ 86\% too large, the neck $\alpha$ on K--H 57\% too large, and the zone-4 M section $\eta$ 14\% too small ($\sigma=46.5\%$).

Spin--orbit coupling lifts the degeneracy of zones 3 and 4 on the AHL face. It raises the frequency of the zone-4 L orbit $\zeta$ by 18\% and lowers that of the zone-3 L orbit $\varepsilon$ by 22\%. The errors decrease in magnitude from $-19\%$ to $-4\%$ for $\zeta$ and from $+86\%$ to $+45\%$ for $\varepsilon$. With no applied potential the rms error falls to 32\%.

The trunk and the M section respond more strongly to the 5$d$ potential than to spin--orbit coupling. With spin--orbit coupling and a potential of 0.4~eV, the trunk $\gamma$ and neck $\alpha$ are 30\% and 13\% too large, while $\eta$ and $\varepsilon$ are 5\% and 8\% too small. The rms error reaches its minimum of 14.1\% at 0.4~eV and rises to 14.6\% at 0.45~eV. Above 0.4~eV the zone-3 L section shrinks rapidly. At 0.45~eV it is 0.86~kT with a heavy band mass ($6.1\,m_e$), and at 0.5~eV no L-centered section is left.

The calculated frequency of the L orbit $\varepsilon$ matches experiment at 0.36~eV, $\eta$ at about 0.53~eV, and the trunk $\gamma$ and the neck $\alpha$ only above 0.55~eV. The zone-4 H and L orbits $\beta$ and $\zeta$ agree best with experiment at $\alpha=0$. For $\beta$ the error grows from $-4\%$ to $-23\%$ as the potential increases from 0 to 0.5~eV. For the seven branches other than $\varepsilon$ the rms error decreases from 14.7\% at 0.4~eV to 11.5\% at 0.5~eV, so only the observed L orbit excludes the larger shift.

The scalar-relativistic calculation with $\alpha=0.5$~eV gives $\sigma=15.6\%$, close to the best spin--orbit value. The small rms error masks an ambiguity in the orbit assignments. Without spin--orbit coupling zones 3 and 4 are degenerate on the AHL face, so the band-index orbits $\beta$, $\varepsilon$, and $\zeta$ that touch it are not well defined.

\begin{figure}[tbp]
\includegraphics[width=\columnwidth]{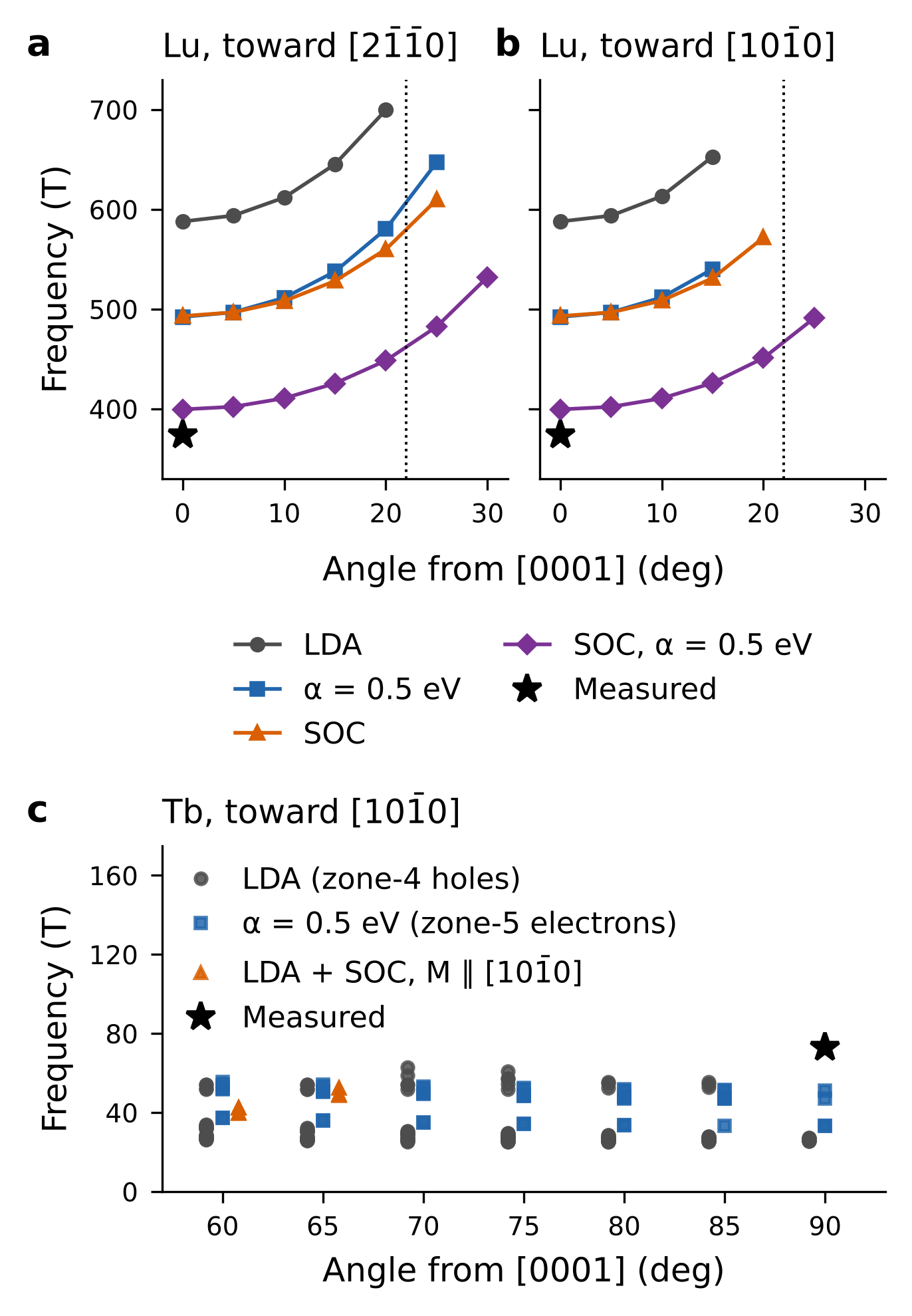}
\caption{Lu neck frequency on K--H (zone 4) for fields tilted from [0001] toward (a) [2$\bar1\bar1$0] and (b) [10$\bar1$0]. Circles show LDA, squares the 0.5~eV potential alone, triangles spin--orbit coupling (SOC) alone, and diamonds both corrections. The star marks the measured frequency along [0001]~\cite{hoekstra71,johanson84}. The dotted lines mark the measured cutoff at 22$^\circ$~\cite{hoekstra71}. (c) For Tb, all orbits found between 20 and 300~T in this angular range belong to majority pockets. The star in (c) marks the measured 73~T frequency along [10$\bar1$0]~\cite{mattocks77tb}. The angular offsets of 0.8$^\circ$ separate the three sets of calculated points.}
\label{fig:lulow}
\end{figure}

Hoekstra and Phillips first observed the $\alpha$ branch in pulsed fields. They measured 375~T and $m^*=0.38\pm0.05\,m_e$ along [0001]. The frequency increases with tilt and the branch ends at 22$^\circ$ in both symmetry planes~\cite{hoekstra71}. Comparing with the APW surface of Keeton and Loucks~\cite{keeton68}, they assigned it to an orbit around H and concluded that the zone-4 electron columns along K--H are pinched off at H; Johanson \textit{et al.} later assigned it to the zone-4 electron neck on K--H~\cite{johanson84}, which is where all our calculations find it.

With spin--orbit coupling and $\alpha=0.4$~eV the band mass along [0001] is $0.27\,m_e$, so $m^*/m_b=1.4$. The calculated neck frequency along [0001] is 588~T in LDA, 492~T with $\alpha=0.5$~eV alone, 493~T with spin--orbit coupling alone, and 399~T with both [Fig.~\ref{fig:lulow}(a, b)]. The range of angles over which the neck orbit exists increases from 20$^\circ$ (toward [2$\bar1\bar1$0]) and 15$^\circ$ (toward [10$\bar1$0]) in LDA to 30$^\circ$ and 25$^\circ$ with both.

The ratios of measured to calculated mass in the spin--orbit calculation with $\alpha=0.4$~eV are $m^*/m_b=1.54$ ($\alpha$, at 15$^\circ$), 1.51 ($\beta$), 1.65 ($\eta$), and 1.48 ($\zeta$). For $\varepsilon$ the band mass ($2.2\,m_e$) exceeds the measured $1.7\,m_e$, because the section is close to the topological change described above. Johanson \textit{et al.} estimated an average enhancement of 2.0 from the electronic specific heat~\cite{johanson84}.

\section{Gadolinium}

\subsection{Fermi surface and frequencies}\label{sec:gdfreq}

In the LDA the conduction electrons of Gd carry $0.751\muB$ per atom (PBE: $0.824\muB$), against $0.63\muB$ measured~\cite{roeland75}; 83\% of the moment is in the 5$d$ states. The exchange splitting of the conduction bands at the high-symmetry points has a median of 0.069~Ry (range 0.057--0.080~Ry), within the range 0.060--0.070~Ry that MY77 inferred from their data~\cite{mattocks77}.

\begin{figure*}[tbp]
\includegraphics[width=\textwidth]{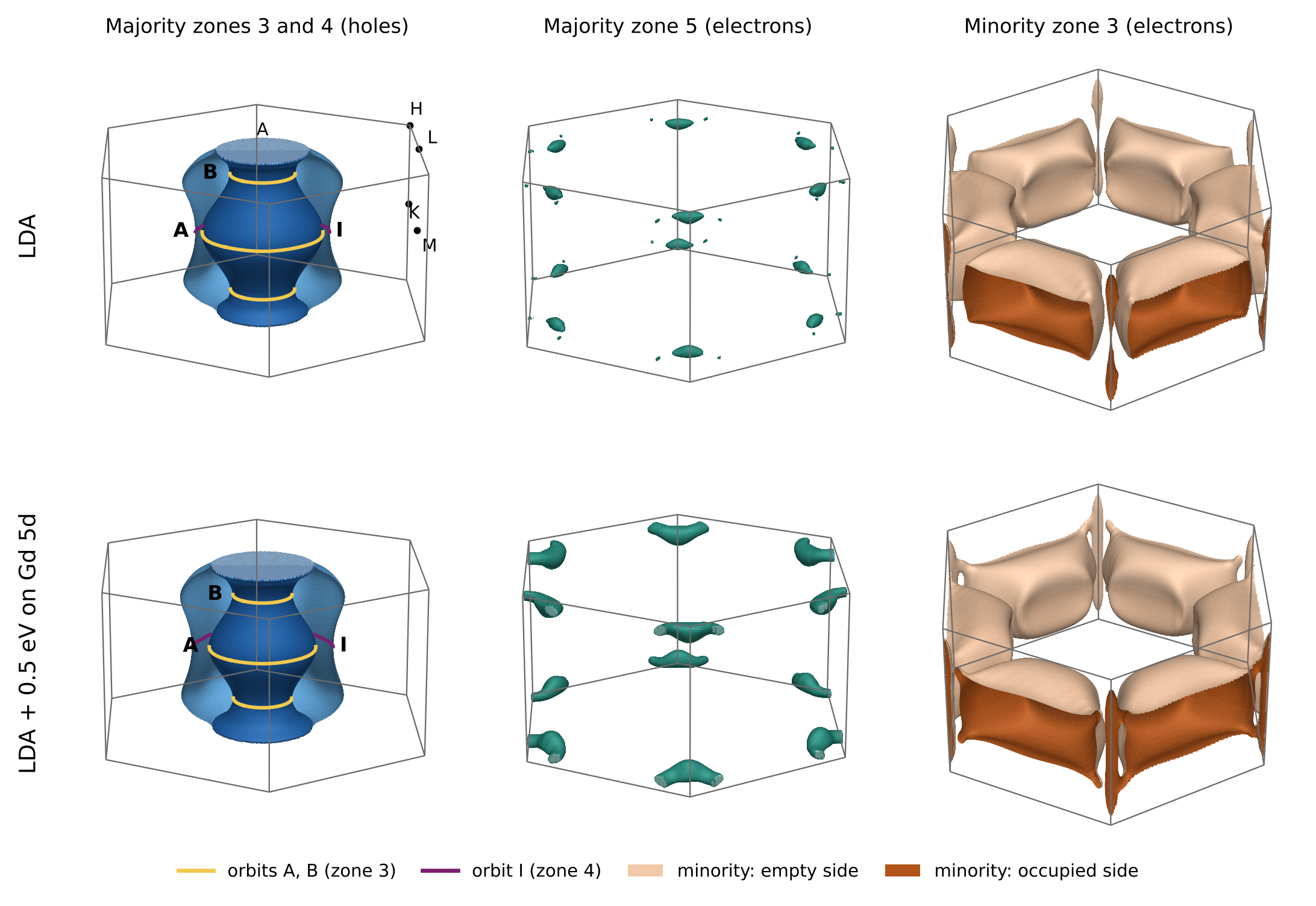}
\caption{Fermi surface of ferromagnetic Gd with the $4f^7$ shell in the core. Both rows show collinear LDA results. The lower row includes a 0.5~eV potential on the 5$d$ states. The left column shows the majority hole sheets along $\Gamma$--A. The front half of zone 4 is cut away to expose zone 3. For $\mathbf B\parallel[0001]$, yellow rings mark the maximum A and neck B of zone 3. The magenta ring marks the minimum I of zone 4. The middle and right columns show the majority zone-5 electron pockets and the minority zone-3 electron pockets at M, respectively.}
\label{fig:fs3d}
\end{figure*}

\begin{figure*}[tbp]
\includegraphics[width=\textwidth]{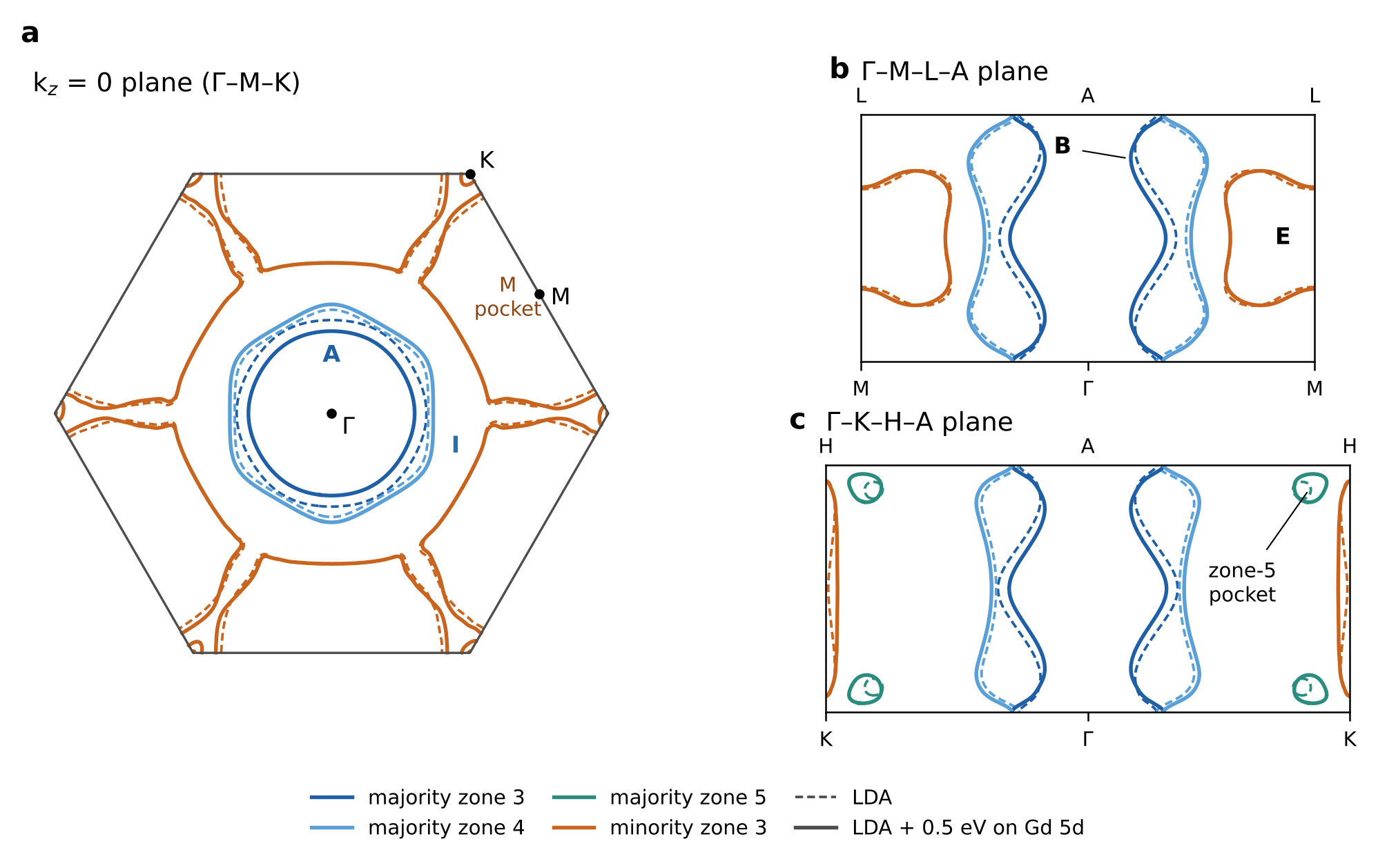}
\caption{Fermi contours of Gd in (a) the $k_z=0$ plane, (b) the $\Gamma$--M--L--A plane, and (c) the $\Gamma$--K--H--A plane. Dashed curves show LDA and solid curves show LDA with $\alpha=0.5$~eV. Dark and light blue denote majority zones 3 and 4, green denotes majority zone 5, and orange denotes minority zone 3. A and I mark the two central hole sections, B the neck, and E the minority pocket at M.}
\label{fig:gdsec}
\end{figure*}

The Fermi surface (Figs.~\ref{fig:fs3d} and \ref{fig:gdsec}) has the main sheets of Y and Lu split by exchange. The majority zone-3 and zone-4 bands both lie above $\EF$ at $\Gamma$ and at A and form two nested hole columns along $\Gamma$--A, which join at the AHL face where the two bands are degenerate without spin--orbit coupling. The extremal sections of the joined column for $\mathbf B\parallel[0001]$ are the zone-3 maximum at $\Gamma$ (MY77's A), the zone-3 neck (B), the zone-4 minimum at $\Gamma$ (I), and a zone-4 maximum on $\Gamma$--A (I$_R$). J is the section of the zone-3 column around A for tilted fields.

The minority zone-3 band forms electron pockets at M, which give E for fields in the basal plane. A small majority zone-5 pocket near the AHL face gives frequencies of 0.05--0.12~kT. Compared with Y and Lu, the exchange field pushes the majority bands down, so that the majority trunk is thinner and the webbing is cut off, and pushes the minority bands up, leaving only the M pockets.

\begin{table*}[tbp]
\caption{dHvA frequencies (kT) of Gd for the branches identified by MY77~\cite{mattocks77}. LDA and PBE with the 4$f$ shell in the core; LDA with spin--orbit coupling in one step; LSDA$+U$ with the 4$f$ in the valence ($U=6.7$, $J=0.7$~eV); LDA with $\alpha$ on the Gd 5$d$ states, collinear and with self-consistent spin--orbit coupling ($\mathbf M\parallel[0001]$); LDA with $\alpha=0.5$~eV and the 4$f$ core spin density scaled by $\lambda=0.94$; QSGW with the 4$f$ in the valence, from Table~II of Ref.~\cite{chantis07}. We follow A, B, and I in the double zone for collinear calculations and by band index with spin--orbit coupling. We follow J by band index in both cases. E: range or midpoint of the M-pocket orbits for $\mathbf B\parallel[2\bar1\bar1 0]$.}
\label{tab:gd}
\footnotesize\setlength{\tabcolsep}{2.5pt}
\begin{ruledtabular}
\begin{tabular}{lcccccccccccc}
branch & $\mathbf B$ & Expt. & PBE & LDA & LDA+SOC & LSDA$+U$ & $\alpha$=0.4 & $\alpha$=0.5 & SOC, 0.4 & SOC, 0.5 & 0.5, $\lambda$=0.94 & QSGW \\
\hline
A (3\up{} max) & [0001] & 4.0 & 4.40 & 5.06 & 5.05 & 5.24 & 4.18 & 3.90 & 4.33 & 4.09 & 4.08 & 3.59 \\
B (3\up{} neck) & [0001] & 1.35 & 0.84 & 1.42 & 1.43 & 1.68 & 1.24 & 1.18 & 1.20 & 1.13 & 1.33 & \\
I (4\up{} min) & [0001] & 6.9 & 5.36 & 5.71 & 5.67 & 6.18 & 6.17 & 6.31 & 6.10 & 6.22 & 6.60 & 5.18 \\
J (around A) & 25$^\circ$\footnotemark[1] & 2.51 & & 2.11 & 2.12 & 2.47 & 2.28 & 2.34 & 2.25 & 2.31 & 2.55 & \\
E (3\dn{} at M) & [2$\bar1\bar1$0] & 4.5 & 3.29--3.66 & 4.21--4.56 & 4.31--4.55 & 4.60--4.86 & 4.28--4.59 & 4.26--4.88 & 4.32 & 4.30 & 4.49--4.92 & \\
\hline
$\sigma$ (\%) & & & & 16.0 & & & 7.6 & 7.6 & 9.4 & 9.6 & 3.1 & \\
\end{tabular}
\end{ruledtabular}
\footnotetext[1]{From [0001] in the (2$\bar1\bar1$0) plane.}
\end{table*}

\begin{figure*}[tbp]
\includegraphics[width=\textwidth]{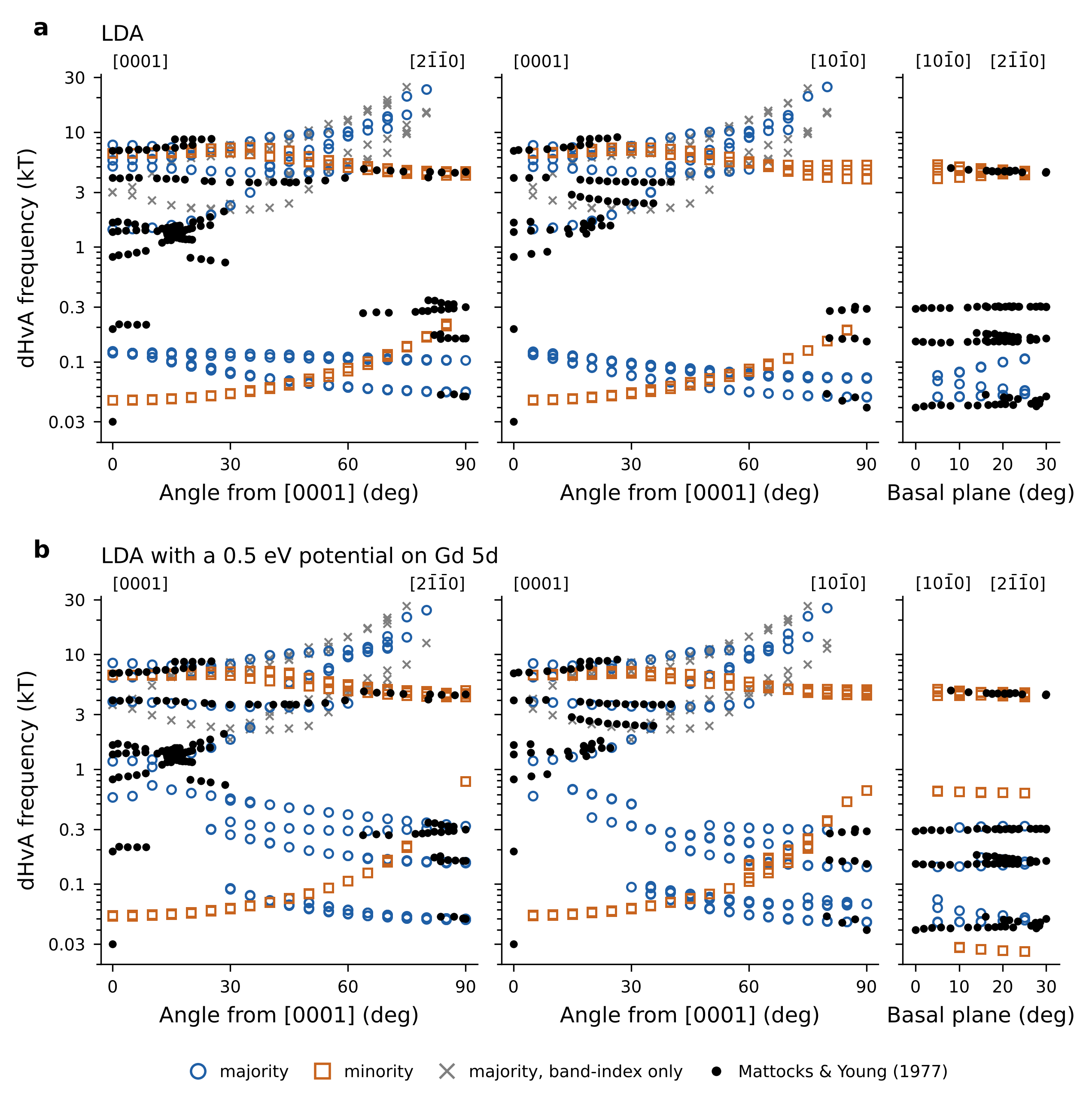}
\caption{Angular dependence of the dHvA frequencies of Gd in (a) collinear LDA and (b) LDA with $\alpha=0.5$~eV on the Gd 5$d$ states. The field rotates from [0001] toward [2$\bar1\bar1$0] (left) or [10$\bar1$0] (middle). In the right panels it rotates in the basal plane from [10$\bar1$0] to [2$\bar1\bar1$0]. The frequency scale is logarithmic. Open circles and squares denote majority and minority orbits with zones 3 and 4 joined across the AHL face. Crosses mark additional majority orbits obtained by following the band index. Filled black circles are the measurements of MY77~\cite{mattocks77}.}
\label{fig:angular}
\end{figure*}

Table~\ref{tab:gd} and Fig.~\ref{fig:angular} compare the frequencies with MY77. Branch A merges with a minimum away from the zone center at 55$^\circ$, close to the measured cutoff of 60$^\circ$. LDA reproduces B and E within 6\%; the larger exchange splitting in PBE shrinks the majority neck B ($-38\%$) and the minority pocket E ($-22\%$).

The rms error for the five branches is 16.0\% in LDA. Of the two central majority hole sections, A is 26\% too large and I is 17\% too small. At $k_z=0$ the two bands are only 0.03--0.17~eV apart at their Fermi crossings, but their orbital compositions differ. The band forming A has 42\% 6$p$ and 58\% 5$d_{xz,yz}$ character. The band forming I has 82\% 5$d_{xy,x^2-y^2}$ and 16\% 5$d_{z^2}$ character.

The low frequencies K, L, F, and G have no counterpart in the unshifted LDA; MY77 could not assign them either. Schirber \textit{et al.} observed the same small frequencies, 28~T, 196~T, and 1.69~kT along [0001], 150~T along [10$\bar1$0], and 52, 170, and 280~T along [2$\bar1\bar1$0], besides A (4.07~kT), B (1.39~kT), and E (4.66~kT)~\cite{schirber77}.

Including spin--orbit coupling in a single diagonalization changes A, B, I, and J by less than 1.3\%. Treating the $4f$ electrons as valence states in LSDA$+U$ reduces the exchange splitting at $\EF$ by about 0.07~eV. The majority frequencies change much as they would under a rigid upward shift of 0.03--0.05~eV. The separation of the bands forming A and I increases by only 0.02--0.06~eV.

Changing $c/a$ by $\pm1\%$ at fixed volume changes A by $\mp0.20$~kT and I by $\pm0.12$~kT; the 106~K lattice~\cite{darnell63} gives $\sigma=15.4\%$. At fixed electron count, either increasing or decreasing the exchange splitting uniformly increases $\sigma$. Since A and I are both hole sections and need opposite corrections, no rigid shift of the majority bands can correct both.

\subsection{Cyclotron masses and magnetic breakdown}

\begin{table}[tbp]
\caption{Gd: measured cyclotron masses $m^*$ of Sondhelm and Young~\cite{sondhelm85} (frequencies in kT as given there), and band masses $m_b$ ($m_e$) of LDA and of LDA with $\alpha=0.5$~eV. E: midpoint of the M-pocket orbits; I$_R$: the zone-4 maximum on $\Gamma$--A ($\gamma_2$).}
\label{tab:gdmass}
\begin{ruledtabular}
\begin{tabular}{lccccc}
orbit & $F_{\mathrm{exp}}$ & $m^*$ & \multicolumn{2}{c}{$m_b$} & $m^*/m_b$ \\
 & & & LDA & $\alpha=0.5$ & $\alpha=0.5$ \\
\hline
A & 4.018 & $1.21\pm0.05$ & 0.78 & 0.88 & 1.37 \\
B & 1.358 & $1.19\pm0.04$ & 0.66 & 0.72 & 1.65 \\
E & 4.475 & $2.28\pm0.03$ & 1.52 & 1.65 & 1.38 \\
I & 6.978 & $2.2\pm0.1$ & 1.24 & 1.33 & 1.66 \\
I$_R$ & 9.236 & $3.2\pm0.2$ & 2.04 & 1.99 & 1.61 \\
\end{tabular}
\end{ruledtabular}
\end{table}

Sondhelm and Young measured the cyclotron masses of the five principal Gd orbits~\cite{sondhelm85} (an earlier set~\cite{younghulbert74} refers to the uncorrected frequencies of Ref.~\cite{young73}). With $\alpha=0.5$~eV the ratio $m^*/m_b$ lies between 1.37 and 1.66, with a mean of 1.53 (Table~\ref{tab:gdmass}); in LDA it is 1.50--1.79. Sondhelm and Young found 1.2--2.1 with their exchange-split RAPW bands and noted that the specific heat implies 3.0--3.2. Their measured frequency of I$_R$ along [0001], 9.24~kT, is 9\% above the calculated 8.43~kT at $\alpha=0.5$~eV.

\begin{table}[tbp]
\caption{Gd: spin--orbit gap $E_g$ between the majority zone-3 and zone-4 bands on their Fermi contour on the AHL face ($\mathbf M\parallel[0001]$), by direction on the face from A--H (0$^\circ$) to A--L (30$^\circ$), and breakdown field $B_0$ [Eq.~(\ref{eq:mb})] of the J orbit at tilt $\theta$ from [0001] in the (2$\bar1\bar1$0) plane with $E_g=8.8$~meV.}
\label{tab:gap}
\begin{ruledtabular}
\begin{tabular}{lccccccc}
angle on face & 0$^\circ$ & 5$^\circ$ & 10$^\circ$ & 15$^\circ$ & 20$^\circ$ & 25$^\circ$ & 30$^\circ$ \\
$E_g$ (meV) & 8.83 & 8.51 & 7.58 & 6.36 & 4.47 & 1.54 & 0.00 \\
\hline
tilt $\theta$ & 15$^\circ$ & 20$^\circ$ & 25$^\circ$ & 30$^\circ$ & 35$^\circ$ & & \\
$B_0$ (T) & 4.1 & 3.1 & 2.5 & 2.1 & 1.9 & & \\
\end{tabular}
\end{ruledtabular}
\end{table}

With $\mathbf M\parallel[0001]$ spin--orbit coupling opens a gap between the majority zone-3 and zone-4 bands on the AHL face that is 8.8~meV on A--H and vanishes on A--L (Table~\ref{tab:gap}); with $\mathbf M\perp c$ the face stays degenerate because the antiunitary operation $T\{C_{2z}|\mathbf c/2\}$ then squares to $-1$ there.

For fields in the (2$\bar1\bar1$0) plane the J orbit crosses the face on A--H with $B_0=1.9$--4.1~T, so magnetic breakdown is partial at the experimental fields of 3--9~T; for fields in the (10$\bar1$0) plane it crosses on A--L, where breakdown is complete. At $25^\circ$ the estimated tunneling probability ranges from 0.43 at 3~T to 0.76 at 9~T. Both the orbit that follows a single band and the orbit that tunnels across the gap can contribute to the oscillations. The gap anisotropy may explain why J was observed in only one rotation plane~\cite{mattocks77}. A quantitative test requires the gap at the actual magnetization direction and the amplitudes of the competing orbits.

\subsection{Raising the 5$d$ states}

\begin{table}[tbp]
\caption{Gd, collinear LDA with a potential $\alpha$ on the 5$d$ states: frequencies (kT), separation $\Delta$ of the majority zone-3 and zone-4 bands at their Fermi crossings (mean of $\Gamma$--M and $\Gamma$--K), conduction-electron moment $m_v$, and $\sigma$.}
\label{tab:gdscan}
\begin{ruledtabular}
\begin{tabular}{cccccccc}
$\alpha$ (eV) & A & B & I & J & $\Delta$ (eV) & $m_v$ ($\mu_\mathrm{B}$) & $\sigma$ (\%) \\
\hline
0.0 & 5.06 & 1.42 & 5.71 & 2.11 & 0.08 & 0.751 & 16.0 \\
0.3 & 4.43 & 1.29 & 6.05 & 2.23 & 0.19 & 0.752 & 9.1 \\
0.4 & 4.18 & 1.24 & 6.17 & 2.28 & 0.23 & 0.754 & 7.6 \\
0.5 & 3.90 & 1.18 & 6.31 & 2.34 & 0.28 & 0.756 & 7.6 \\
0.6\footnotemark[1] & 3.60 & 1.12 & 6.46 & 2.41 & 0.32 & 0.756 & 9.6 \\
0.7\footnotemark[1] & 3.28 & 1.05 & 6.62 & 2.50 & 0.37 & 0.757 & 13.0 \\
1.0\footnotemark[1] & 1.98 & 0.72 & 7.08 & 2.77 & 0.56 & 0.766 & 37.1 \\
Expt. & 4.0 & 1.35 & 6.9 & 2.51 & & 0.63 & \\
\end{tabular}
\end{ruledtabular}
\footnotetext[1]{An additional band crosses $\EF$.}
\end{table}

The potential of Eq.~(\ref{eq:alpha}) raises the band forming I relative to the band forming A because the I band has more $d$ character (Table~\ref{tab:gdscan}). At $\alpha=0.5$~eV the zone-3 band at $\Gamma$ moves down relative to $\EF$ by 0.41~eV and the zone-4 band up by 0.06~eV. The number of holes per cell falls from 0.077 to 0.060 in the zone-3 column and rises from 0.173 to 0.192 in the zone-4 column. In the collinear calculation the frequencies of A and I vary nearly linearly with $\alpha$, A decreasing and I increasing. B decreases, J increases, and E stays within 2\% of experiment near the optimum. The rms error falls from 16.0\% to 7.6\% at 0.4--0.5~eV. Over the 21 measured points away from the symmetry directions [Fig.~\ref{fig:angular}(b)], the rms deviation falls from 18.0\% to 7.4\%.

The shift also enlarges the majority zone-5 pocket, which then gives 0.05, 0.15, and 0.32~kT for $\mathbf B\parallel[2\bar1\bar10]$ against the measured N (0.05~kT), G (0.16~kT), and F (0.30~kT). At and above 0.6~eV an additional band crosses $\EF$. The conduction-electron moment changes little, from $0.751\muB$ in LDA to $0.757\muB$ at 0.7~eV and $0.766\muB$ at 1.0~eV.

\label{sec:gdsoc}To test the effect of spin--orbit coupling on the residual errors in Gd, we repeated the $\alpha=0.4$ and 0.5~eV calculations with self-consistent spin--orbit coupling and $\mathbf M\parallel[0001]$. The conduction-electron moment is unchanged (1.51$\muB$ per cell). The frequencies change by at most 6\% (Table~\ref{tab:gd}): A rises by 4--5\%, B falls by 3--4\%, I and J fall by 1--2\%, and the midpoint of E falls by 3--6\%. The rms error increases from 7.6\% in the collinear calculation to 9.4\% at 0.4~eV and 9.6\% at 0.5~eV with spin--orbit coupling. The remaining errors of B ($-8$ to $-16\%$), I ($-9$ to $-12\%$), and J ($-7$ to $-10\%$) are all negative.

We fixed $\mathbf M$ along [0001]. In the experiment, the magnetization rotates with the field, so the measured E and J orbits correspond to different magnetization directions from the one used in the calculation. We also use the band-index orbit for J, although magnetic breakdown is appreciable at 25$^\circ$ ($B_0\approx2.5$~T).

\label{sec:gdneed}\begin{figure}[tbp]
\includegraphics[width=\columnwidth]{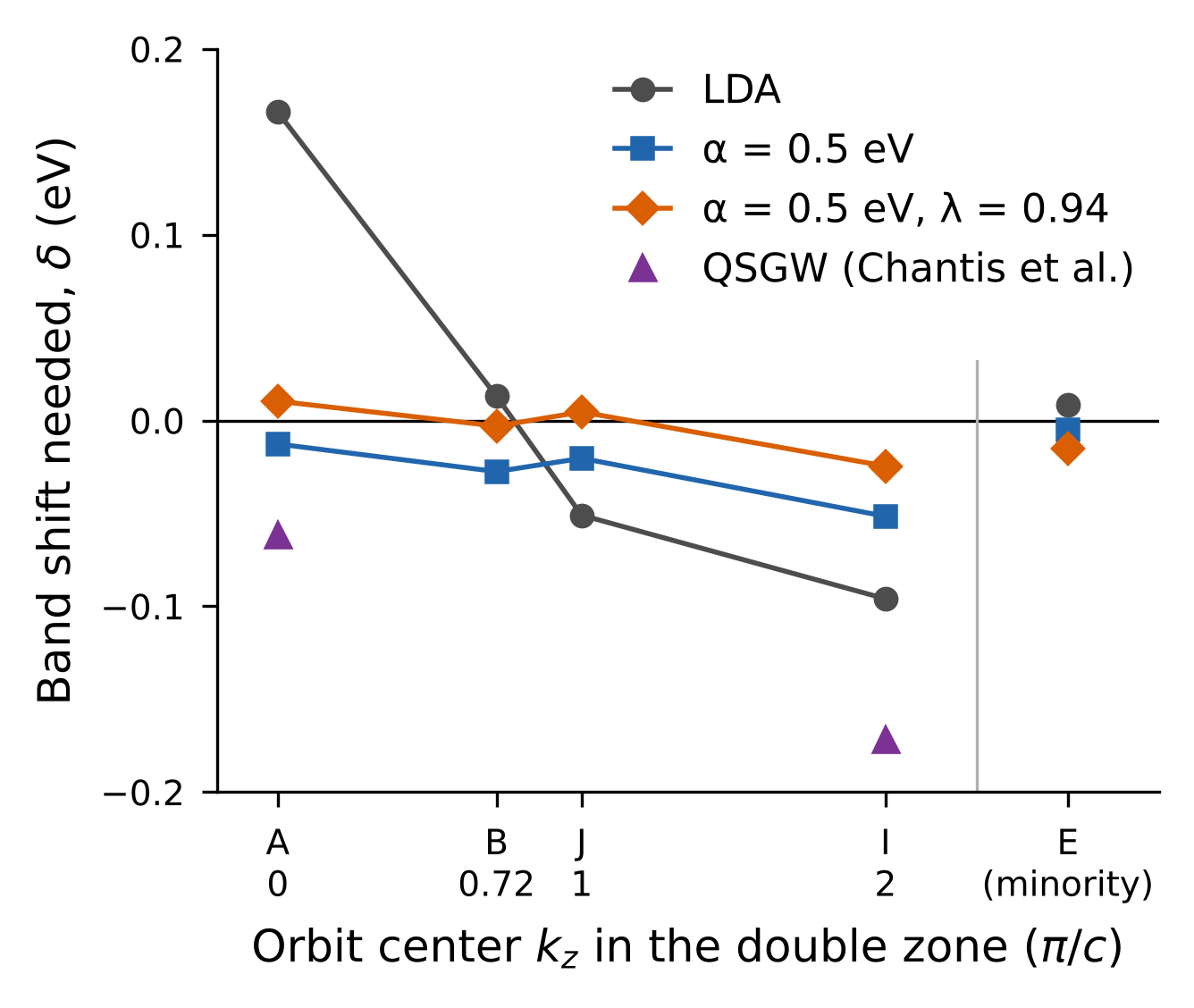}
\caption{Gd band displacements $\delta$ required to reproduce the measured frequencies [Eq.~(\ref{eq:dFdE})]. Positive $\delta$ lowers a band relative to $\EF$. The numbers below A, B, J, and I give $k_z$ in units of $\pi/c$ for the majority orbits in the double zone. E is shown separately for the minority M pocket. The two shifted LDA calculations use $\alpha=0.5$~eV with the full core spin density or with 94\% of it ($\lambda=0.94$). QSGW values follow from the frequencies in Ref.~\cite{chantis07}.}
\label{fig:need}
\end{figure}

A and I lie in the same reduced-zone plane. In the double-zone representation of Fig.~\ref{fig:need} they appear at 0 and $2\pi/c$. In LDA the energy corrections they require differ by about 0.26~eV, an estimate of the error in the relative band energies at the two Fermi crossings.

Chantis \textit{et al.}~\cite{chantis07} obtained 3.585 and 5.177~kT for A and I in QSGW. Compared with our LDA results, A moves closer to the measured 4.0~kT and I moves farther from 6.9~kT. Linear interpolation of their frequencies as a function of $\EF$ gives displacements of $-0.062$ and $-0.172$~eV, respectively. The difference falls to 0.11~eV, although both majority bands still need to move up (Fig.~\ref{fig:need}).

The QSGW calculation assigns the branches $\alpha_1$ and $\gamma_1$, corresponding in frequency to A and I, to majority $5d$ and $6s$ bands, respectively. In our calculation, the band forming I has almost entirely $5d$ character at the Fermi contour. Because hybridization varies along a band, its atomic origin does not specify its orbital weights at the Fermi crossing. Comparing frequencies alone cannot resolve this difference in assignment. We use the projections at the LDA crossings to interpret the response to the applied potential.

With $\alpha=0.5$~eV we also varied the core spin density, $m_c\to\lambda m_c$. Scaling by $\lambda=0.94$ reduces the integrated core spin from 7 to $6.58\mu_B$ and lowers $\sigma$ to 3.1\%, but the M pockets then nearly touch, and at $\lambda=0.9$ they join. The exchange--correlation field depends nonlinearly on the magnetization, so the fit cannot be interpreted as a 6\% reduction of the $4f$--$5d$ exchange constant. Reproducing the measured conduction moment alone would require $\lambda\approx0.6$, far below the value at which the M pockets join.

\subsection{Pressure dependence}\label{sec:gdp}

Schirber \textit{et al.} measured $d\ln F/dP$ of eight Gd cross sections~\cite{schirber77}. Although the linear compressibilities of Gd are nearly isotropic ($0.849$ and $0.809\times10^{-3}$~kbar$^{-1}$ along $c$ and $a$), the derivatives vary in sign and size: $+0.012$ (A), $+0.005$ (B), and $+0.007$~kbar$^{-1}$ (E) for the large orbits, against the free-electron value $2(2\kappa_a+\kappa_c)/3=$ $+0.00165$~kbar$^{-1}$, and $-0.12$~kbar$^{-1}$ for the 52~T orbit along [2$\bar1\bar1$0], which extrapolates to zero near 8~kbar. Because the derivatives depend on how the bands move relative to each other under compression, they test whether $\alpha$ describes the bands or only compensates for an error of their positions at one volume.

We compressed the lattice in steps of 2.5~kbar up to 10~kbar at fixed $\alpha$, with $a$ and $c$ reduced by the measured linear compressibilities. Apart from the midpoint of E, the frequencies of the orbits we tracked change almost linearly with pressure in this range. Table~\ref{tab:gdp} gives the slope of a straight line through the points at 0, 2.5, and 5~kbar, divided by $F(0)$,
\begin{equation}
 D=\frac{1}{F(0)}\frac{\Delta F}{\Delta P}.
\end{equation}
Schirber \textit{et al.} determined $D$ for the small orbits from frequencies measured up to 4~kbar (their Fig.~2 for N). For the large orbits they obtained the initial logarithmic derivative from phase shifts below 25~bar. A quadratic fit through all five pressures gives initial slopes within $5\times10^{-4}$~kbar$^{-1}$ of $D$ for every orbit except N, for which it gives $-0.074$~kbar$^{-1}$.

At $\alpha=0.5$~eV the slope of A rises from $6.3$ to $10.8\times10^{-3}$~kbar$^{-1}$, close to the measured $12\times10^{-3}$. For B the slope increases from 7.3 to $10.6\times10^{-3}$~kbar$^{-1}$, farther from the measured $5\times10^{-3}$~kbar$^{-1}$. For E the extremum near M is flat. The midpoint of the calculated frequency range varies nonmonotonically with pressure, so we exclude E from the slope comparison.

For the 153~T section we obtain $D=-0.039$~kbar$^{-1}$, close to the measured $-0.04$~kbar$^{-1}$ for the 170~T orbit G. The candidate for N decreases from 49~T at zero pressure to 40, 32, 25, and 17~T at 2.5, 5, 7.5, and 10~kbar. Its slope, $D=-0.071$~kbar$^{-1}$, is 60\% of the measured $-0.12$~kbar$^{-1}$. Linear extrapolation gives zero frequency near 14~kbar, compared with about 8~kbar in experiment. The band mesh limits the accuracy of these small zone-5 frequencies to several tesla (Appendix~\ref{app:checks}). The 28 and 196~T orbits along [0001] remain unassigned.

\begin{table}[tbp]
\caption{Gd. Calculated zero-pressure frequencies (kT) and pressure slopes $D$ (straight line through 0, 2.5, and 5~kbar, divided by $F(0)$), compared with the measurements of Ref.~\cite{schirber77}. Slopes in $10^{-3}$~kbar$^{-1}$. N, G and F are candidate assignments of the majority zone-5 pocket; E is omitted because its midpoint changes nonmonotonically with pressure.}
\label{tab:gdp}
\begin{ruledtabular}
\begin{tabular}{lccccc}
 & \multicolumn{2}{c}{LDA} & \multicolumn{2}{c}{$\alpha=0.5$~eV} & Expt. \\
Orbit & $F$ & $D$ & $F$ & $D$ & \\
\hline
A [0001] & 5.058 & 6.3 & 3.904 & 10.8 & 12 \\
B [0001] & 1.426 & 7.3 & 1.176 & 10.6 & 5 \\
I [0001] & 5.709 & 0.7 & 6.309 & 0.1 & --- \\
N [2$\bar1\bar1$0] & --- & --- & 0.049 & $-71$ & $-120$ \\
G [2$\bar1\bar1$0] & --- & --- & 0.153 & $-39$ & $-40$ \\
F [2$\bar1\bar1$0] & --- & --- & 0.320 & $-33$ & --- \\
\end{tabular}
\end{ruledtabular}
\end{table}

\section{Terbium}\label{sec:tb}

Tb is the only heavy magnetic rare earth besides Gd for which dHvA frequencies have been reported. Mattocks and Young first observed a single frequency, $73.0\pm0.9$~T at $\mathbf B\parallel[10\bar10]$ with $m^*=0.58\pm0.05\,m_e$~\cite{mattocks77tb}. In Tb the magnetization stays within 8$^\circ$ of the basal plane even at the highest fields, and the frequency was obtained assuming $8\pi M/3=23$~kG. The oscillations persisted for all field directions from [10$\bar1$0] to [0001] with a frequency constant within 4\%, died out 19$^\circ$ from [10$\bar1$0] in the basal plane, and showed beats from two or more components differing by less than 5\%. Mattocks and Young assigned the orbit tentatively to a small closed minority-spin surface at H, obtained from an RAPW band structure split by 0.048~Ry.

Young \textit{et al.}\ later measured the oscillations in basal-plane fields in crystals with a residual resistance ratio above 700, at about 1~K and 6.9--7.8~T~\cite{young82tb}. They found four branches between 4 and 6~kT. From their figure, with the angle counted from [10$\bar1$0], one can distinguish a branch near 5.0~kT within 7$^\circ$ of [10$\bar1$0] and from 21$^\circ$ to [2$\bar1\bar1$0] (30$^\circ$); a branch at 5.2--5.35~kT from 11$^\circ$ to [2$\bar1\bar1$0]; a branch near 5.7~kT between 11 and 18$^\circ$; and a branch near 4.7~kT only within a few degrees of [2$\bar1\bar1$0], which disappeared when the field was tipped more than 0.8$^\circ$ out of the basal plane. At [2$\bar1\bar1$0] the three lower branches are nearly equally spaced at about 4.7, 4.95, and 5.25~kT. The 73~T frequency was seen again, and frequencies of 135 and 255~T appeared within 11.5$^\circ$ of [2$\bar1\bar1$0].

Young \textit{et al.}\ related the 5~kT branches to the $\beta$ orbit of Gd (4.5~kT), for which scaling the exchange splitting of Gd by $(g-1)J$ predicts 5.3~kT in Tb, and explained the three branches at [2$\bar1\bar1$0] by magnetic breakdown between intersecting majority zone-4 and minority zone-3 sheets. This required majority-band shifts about twice those of the scaling, and left unexplained the weak angular variation of the frequencies and the disappearance of the 5.25~kT branch before the 5.7~kT branch.

With the 4$f^8$ shell in the core ($6\muB$ spin, Table~\ref{tab:pp}) the LDA gives a conduction-electron moment of $0.68\muB$ per atom, unchanged by $\alpha=0.5$~eV. The Fermi surface has the same sheets as that of Gd (Appendix~\ref{app:atlas}).

For basal-plane fields, only the minority zone-3 sheet centered at M gives frequencies between 4 and 6~kT in our calculations. For $\mathbf B\parallel[2\bar1\bar1 0]$ it has two extremal orbits, a minimum through M and a maximum displaced by 0.23~\AA$^{-1}$ along the field: 5.00 and 5.22~kT in LDA ($m_b=1.61$ and $1.64\,m_e$), and 4.91 and 5.19~kT with spin--orbit coupling and $\mathbf M\parallel[10\bar10]$. These agree with the measured branches at 4.95 and 5.25~kT within about 1\%, without an intersection of majority and minority sheets.

The minimum depends on the direction of the magnetization: with $\mathbf M\parallel\mathbf B\parallel[2\bar1\bar1 0]$ the two orbits are 4.64 and 5.13~kT ($m_b=1.94$ and $1.69\,m_e$). Rotating the magnetization from [10$\bar1$0] to [2$\bar1\bar1$0] lowers the minimum by 0.27~kT to a frequency close to the 4.7~kT branch. At a fixed magnetization direction, two extrema cannot account for three simultaneous frequencies. With $\alpha=0.5$~eV the two extrema merge into a single orbit of 5.04~kT, so the observed splitting favors the unshifted bands.

At $15^\circ$ from [10$\bar1$0] the LDA maximum rises to 5.32~kT. Another M section gives 5.51--5.54~kT at 10--15$^\circ$, about 3\% below the branch near 5.7~kT. Within $5^\circ$ of [10$\bar1$0] the calculated orbits are 5.3--6.2~kT, above the measured 5.0~kT. The calculation also leaves unexplained the strong tilt dependence of the 4.7~kT branch and the 135 and 255~T frequencies.

The minority zone-3 and zone-4 bands, degenerate at H without spin--orbit coupling, lie 19~meV above $\EF$ at H in LDA and 4~meV below it with $\alpha=0.5$~eV; with spin--orbit coupling ($\mathbf M\parallel[10\bar10]$) the corresponding level is 18~meV above $\EF$. A shift of a few tens of meV in the minority bands at H could produce a closed 73~T orbit. The Gd comparison suggests that the uncertainty in the exchange splitting exceeds this shift.

None of our calculations contains a minority orbit between 20 and 300~T. The calculated small orbits near [10$\bar1$0] are majority pockets [Fig.~\ref{fig:lulow}(c)]: zone-4 hole pockets of 25--74~T in LDA ($m_b=0.15$--$0.39\,m_e$), a zone-5 electron pocket near A--H of 33--59~T with $\alpha=0.5$~eV, and, with spin--orbit coupling, hole pockets of 39--52~T only 25--30$^\circ$ from [10$\bar1$0].

The majority pockets approach 73~T only over narrow angular intervals. Their frequencies vary by a factor of two or more, whereas the measured frequency varies by at most 4\% between [10$\bar1$0] and [0001]. The minority band edge at H remains a possible origin of this branch. The 73~T data do not distinguish among the calculations, but the splitting near 5~kT favors unshifted LDA. The spin-only core omits the orbital moment of the $4f^8$ shell. Its effect on these orbits remains unknown.

\section{Scandium}\label{sec:sc}

The similarity of the Fermi surfaces of Sc and Y allows us to test whether the error in the relative $d$-band position extends to a 3$d$ metal. Schirber \textit{et al.}\ searched the (0001) plane and directions up to 70$^\circ$ from [0001] in a crystal with a residual resistance ratio of about 400 and found only two frequencies~\cite{schirber83}: $\gamma$, $19.4\pm0.1$~kT along [0001] with $m^*=4.1\pm0.2$, and $\eta$, $5.4\pm0.1$~kT along [2$\bar1\bar1$0] with $m^*=4.4\pm0.2$. Both could be followed only a few degrees from the symmetry direction.

In the band structure of Fleming and Loucks~\cite{fleming68} the Fermi surface consists of third- and fourth-band hole sheets centered at $\Gamma$, topologically like those of Y, and several smaller orbits were expected to be seen more easily than $\gamma$: $\alpha$ (third-band post at $\Gamma$), $\delta$ (pockets at H), $\varepsilon$ (webbing at L), and $\zeta$ (third band at M). None was observed, although the Dingle temperatures (below 0.1~K for $\gamma$, 0.4~K for $\eta$) make poor sample quality an unlikely explanation. Schirber \textit{et al.}\ proposed to lower the third band at $\Gamma$, by about 55~mRy relative to Fleming and Loucks, which pinches off $\alpha$ and, with it, $\zeta$, and to raise the degenerate third and fourth bands at H slightly, which removes $\delta$~\cite{schirber83}. They also predicted a K-centered orbit of about 13~kT with a mass of about 5 for $\mathbf B\parallel[10\bar10]$.

As in Y, the third and fourth conduction bands cross $\EF$ in LDA. We count them above the 3$s$3$p$ semicore bands. The fourth-band hole sheet gives $\gamma$ at 18.94~kT along [0001] (centered at $\Gamma$, $-2.4$\%) and $\eta$ at 4.31~kT along [2$\bar1\bar1$0] (centered at M, $-20$\%).

The LDA also gives all four unobserved sections of the non-self-consistent APW calculation (Table~\ref{tab:sc}): $\alpha$ at 5.5--5.7~kT, because the third band lies 0.51~eV above $\EF$ at $\Gamma$; $\delta$ at 0.26--0.34~kT, because the degenerate third and fourth bands lie 0.165~eV below $\EF$ at H; $\varepsilon$ at 2.3 and 3.1~kT at L; and $\zeta$ at 13.0~kT at M. Along [10$\bar1$0] the largest orbit is a third-band orbit of 30~kT centered between $\Gamma$ and M; no K-centered orbit of the size predicted by Schirber \textit{et al.}\ appears in any of our calculations.

\begin{figure*}[tbp]
\includegraphics[width=\textwidth]{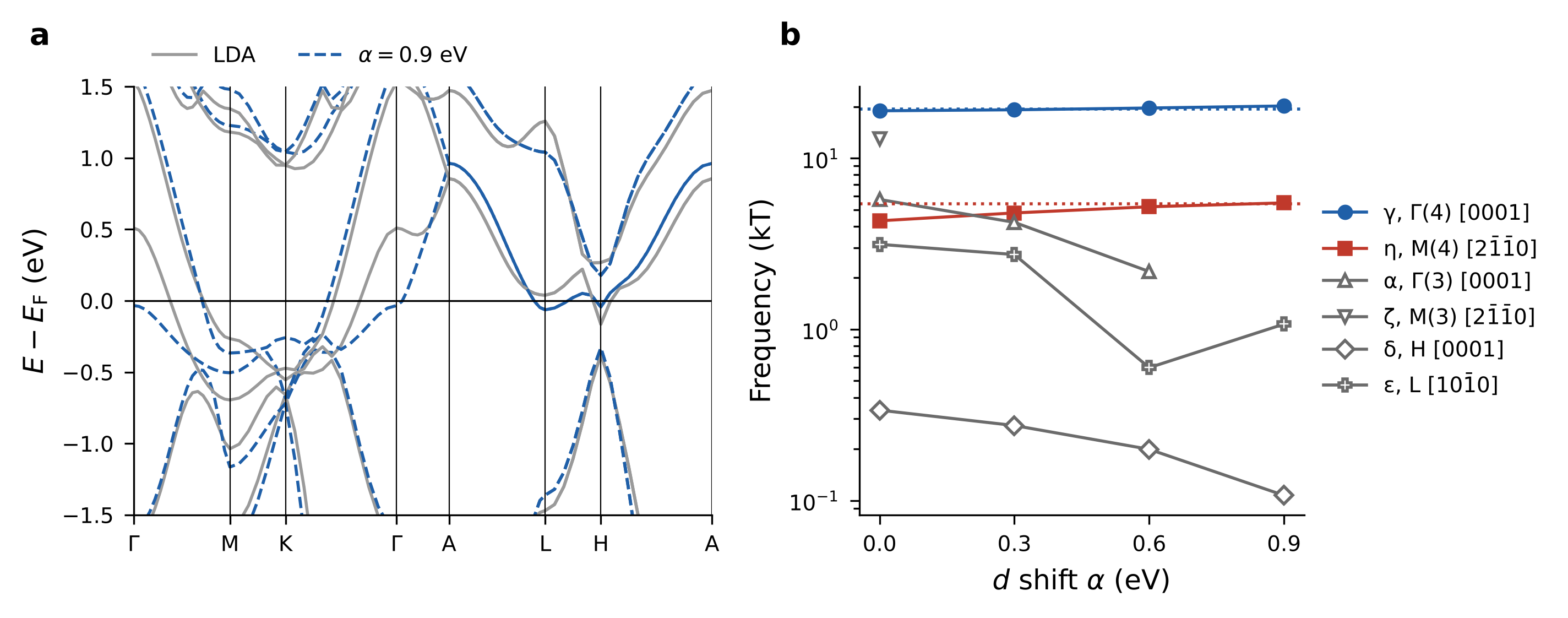}
\caption{hcp Sc. (a) Bands near $\EF$ along $\Gamma$--M--K--$\Gamma$--A--L--H--A in LDA (solid) and with $\alpha=0.9$~eV (dashed). (b) Calculated frequencies versus the 3$d$ potential. Filled symbols denote the observed branches $\gamma$ and $\eta$, and open symbols the unobserved branches $\alpha$, $\zeta$, $\delta$, and $\varepsilon$. Dotted lines give the measured frequencies~\cite{schirber83}. For sections with two orbits (Table~\ref{tab:sc}), we plot the higher frequency. A missing point indicates that the section disappears. The frequency axis in (b) is logarithmic. On A--L--H--A each pair of degenerate bands gives two coincident curves.}
\label{fig:sc}
\end{figure*}

The potential of Eq.~(\ref{eq:alpha}) on the 3$d$ states was applied with $\alpha=0.3$, 0.6, and 0.9~eV (Fig.~\ref{fig:sc}, Table~\ref{tab:sc}). It improves $\eta$ to 4.78, 5.20, and 5.48~kT ($-11$, $-3.7$, and $+1.5$\%), while $\gamma$ increases by 6.7\% over the full interval (19.19, 19.66, and 20.21~kT). The third band at $\Gamma$, which has little $d$ weight, falls relative to $\EF$ from $+0.51$~eV (LDA) to $+0.32$, $+0.14$, and $-0.03$~eV [Fig.~\ref{fig:sc}(a)]. The $\zeta$ orbit disappears at 0.3~eV, $\alpha$ shrinks to 4.2 and 2.2~kT at 0.3 and 0.6~eV, and at 0.9~eV the post is pinched off at $\Gamma$, which is the modification proposed by Schirber \textit{et al.}

On the AHL face the degenerate level at H rises from $-0.165$ to $-0.131$, $-0.090$, and $-0.045$~eV, much less than the third band at $\Gamma$ falls, so that the $\delta$ pockets shrink (0.08--0.11~kT at 0.9~eV) but remain at every $\alpha$. At L the degenerate third and fourth bands lie 15~meV below $\EF$ at 0.6~eV and 64~meV below it at 0.9~eV, giving pockets of 0.2--1.1~kT. At 0.9~eV the third band also gives A-centered orbits of 13.7--15.5~kT for basal-plane fields. Neither set of orbits was observed.

Spin--orbit coupling, which in Y and Lu determines the orbits on the AHL face, does not remove the $\delta$ pockets in Sc. Included self-consistently (LDA, fully relativistic potential with the same radii), it splits the degenerate level at H by only 5~meV ($-0.167$ and $-0.162$~eV), leaves $\delta$ at 0.26 and 0.33--0.35~kT, and changes $\gamma$, $\eta$, $\alpha$, $\zeta$, and $\varepsilon$ by at most 0.01~kT. The measured $\eta$ frequency favors a positive shift. The other sections give a weaker constraint because an orbit can escape detection even when the corresponding pocket exists.

In Sc the measured cyclotron masses are 4.1 and 4.4 in units of $m_e$. The corresponding band masses are 3.66 ($\gamma$) and 2.06 ($\eta$) in LDA and 2.93 and 2.42 with $\alpha=0.6$~eV. The ratios $m^*/m_b$ are 1.12 and 2.1 in LDA and 1.40 and 1.8 with the shift. The enhancement is larger for $\eta$ than for $\gamma$ in both calculations.

\begin{table*}[tbp]
\caption{hcp Sc: calculated orbits (kT) and band masses (in parentheses) for the sections named by Fleming and Loucks~\cite{fleming68}, compared with Schirber \textit{et al.}~\cite{schirber83} ($m^*$ in parentheses). ---: section absent.}
\label{tab:sc}
\begin{ruledtabular}
\begin{tabular}{llccccc}
orbit, $\mathbf B$ & center & LDA & $\alpha=0.3$ & $\alpha=0.6$ & $\alpha=0.9$ & Expt. \\
\hline
$\gamma$ [0001] & $\Gamma$ (4) & 18.94 (3.66) & 19.19 (3.23) & 19.66 (2.93) & 20.21 (2.69) & 19.4 (4.1) \\
$\eta$ [2$\bar1\bar1$0] & M (4) & 4.31 (2.06) & 4.78 (2.26) & 5.20 (2.42) & 5.48 (2.41) & 5.4 (4.4) \\
$\alpha$ [0001] & $\Gamma$ (3) & 5.74 & 4.22 & 2.18 & --- & --- \\
$\zeta$ [2$\bar1\bar1$0] & M (3) & 13.0 & --- & --- & --- & --- \\
$\delta$ [0001] & H (3, 4) & 0.26, 0.34 & 0.19, 0.27 & 0.13, 0.20 & 0.08, 0.11 & --- \\
$\varepsilon$ [10$\bar1$0] & L (3, 4) & 2.31, 3.14 & 2.13, 2.74 & 0.60 & 0.23, 1.07 & --- \\
$E_3(\Gamma)-\EF$ (eV) & & $+0.51$ & $+0.32$ & $+0.14$ & $-0.03$ & \\
$E_{3,4}(\mathrm H)-\EF$ (eV) & & $-0.165$ & $-0.131$ & $-0.090$ & $-0.045$ & \\
\end{tabular}
\end{ruledtabular}
\end{table*}

\section{Ytterbium}\label{sec:yb}

\subsection{Experiment}

Yb is divalent with a filled 4$f$ shell; the hcp phase, which transforms to fcc~\cite{kayser71,slavin74}, has two 6$s$ electrons per atom and is a compensated semimetal. The first dHvA measurement, by Tanuma \textit{et al.}\ in 1967 on a crystal identified by x rays as fcc, gave frequencies of about 17--40~T for fields in the (111) plane and 143--182~T near [111]~\cite{tanuma67}. The frequencies coincide with later hcp measurements for the corresponding orientations, the basal plane and [0001]. Schirber \textit{et al.}\ found no signal in fcc crystals between 2 and 9~kbar~\cite{schirber81}. An hcp fraction of the sample could have contributed to the 1967 signal.

On hcp crystals Tanuma \textit{et al.}\ measured only frequencies below 200~T~\cite{tanuma70}: 17, 24, and 34~T along [2$\bar1\bar1$0], 20~T along [10$\bar1$0], and 34, 142, and 160~T along [0001]. Slavin and Datars measured the pressure derivatives of the [0001] frequencies up to the transition to fcc at 2.15~kbar~\cite{slavin74} (Sec.~\ref{sec:ybp}).

Schirber, Beaudry, and Jepsen added the basal-plane and oblique orbits~\cite{schirber81}: the smallest orbit, 18~T along [2$\bar1\bar1$0] ($m^*=0.11\,m_e$) and 45$^\circ$ from [0001] in the (2$\bar1\bar1$0) plane, has $d\ln F/dP=-14$ and $-16$\%/kbar, and an orbit of 770~T at 45$^\circ$ ($m^*=0.52\,m_e$) has $-1.2$\%/kbar; an orbit of 180~T with $m^*=0.18\,m_e$ along [2$\bar1\bar1$0] was not followed under pressure. Their LMTO bands gave $-7$ and $-11$\%/kbar for the 18~T orbit.

The pocket sizes depend on how far the 5$d$ and 6$p$ bands overlap the top of the 6$s$ band. Jepsen and Andersen~\cite{jepsen71} compared a relativistic APW band structure of hcp Yb, built from atomic Dirac--Slater charge densities with Slater exchange, with the 1970 data of Tanuma \textit{et al.}~\cite{tanuma70}. They found two second-band hole sheets and three third-band electron pockets, two of them almost purely $d$-like, and concluded that a lowering of the $d$ band by about 10~mRy (0.14~eV) relative to the $sp$ band would bring all calculated frequencies into agreement with experiment.

\subsection{Band calculations}

The scalar-relativistic LDA (Table~\ref{tab:yb}) gives a semimetal with 0.045 electrons and holes per cell, but all its orbits are too large: 321, 876, and 883~T along [0001], and 0.10--0.97~kT in the basal plane, against at most 0.16~kT measured. The 321~T orbit encloses the electron pocket at K. With $\alpha=0.5$~eV the Fermi energy rises by 0.30~eV, the band overlap increases (0.087 carriers per cell), and the pockets change shape: the [0001] orbits become 46, 77, and 205~T and the basal-plane orbits 6--796~T. Several large basal-plane sections remain.

The pressure slopes between 0 and 4~kbar (isotropic compression, volume compressibility $7\times10^{-3}$~kbar$^{-1}$~\cite{slavin74}) are $-0.1$, $-1.2$, and $+1.6$~T/kbar for the 46, 77, and 205~T orbits; unshifted LDA gives $-0.5$, $-2.5$, and $-2.2$~T/kbar for the 321, 876, and 883~T orbits. The slopes span both signs and are comparable in magnitude to the measured values.

\begin{table*}[tbp]
\caption{Extremal orbits of hcp Yb (T, scalar-relativistic, frequencies below 1~kT, tentative below 20~T): LDA and $\alpha=0.5$~eV at 0 and 4~kbar, compared with the frequencies of Tanuma \textit{et al.}~\cite{tanuma70} and the pressure derivatives of Slavin and Datars~\cite{slavin74} (T/kbar, in parentheses). $n$: electrons (= holes) per cell.}
\label{tab:yb}
\begin{ruledtabular}
\begin{tabular}{lccc}
 & LDA & $\alpha=0.5$~eV & Expt. \\
\hline
{}[0001] & 321, 876, 883 & 46, 77, 205 & 34, 142, 160 \\
$dF/dP$ & $-0.5$, $-2.5$, $-2.2$ & $-0.1$, $-1.2$, $+1.6$ & ($-1.2$, $+0.30$, $-0.78$) \\
{}[2$\bar1\bar1$0] & 119, 196, 485, 497, 638, 970 & 6, 175, 677, 796 & 17, 24, 34 \\
{}[10$\bar1$0] & 97, 543, 574, 611, 968 & 8, 86, 187 & 20 \\
$n$ & 0.045 & 0.087 & \\
\end{tabular}
\end{ruledtabular}
\end{table*}

\begin{figure*}[tbp]
\begingroup
\setlength{\unitlength}{\dimexpr\textwidth/1000\relax}%
\begin{picture}(1000,381)
\put(0,0){\includegraphics[width=\textwidth]{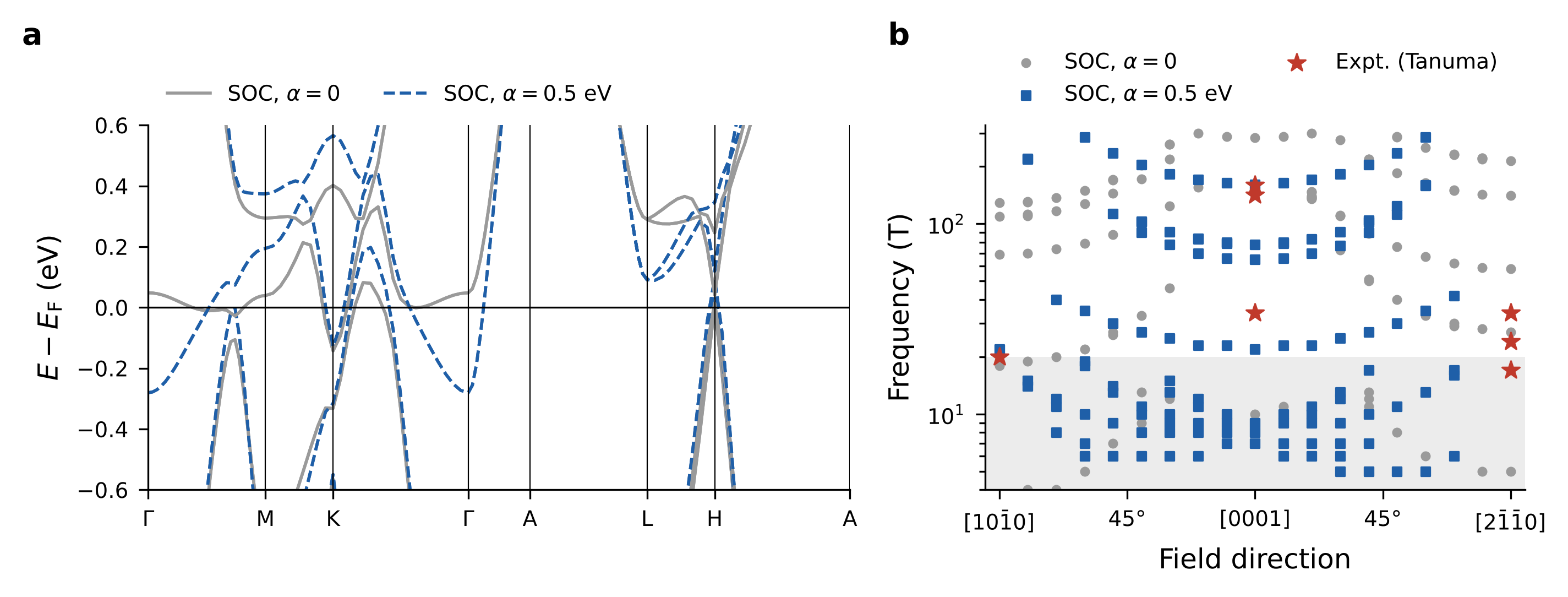}}
\put(643,164){\makebox(0,0)[bl]{\small$\dagger$}}
\end{picture}%
\endgroup
\caption{hcp Yb with self-consistent spin--orbit coupling on the $54\times54\times30$ mesh. (a) Bands near $\EF$ along $\Gamma$--M--K--$\Gamma$--A--L--H--A for $\alpha=0$ (solid) and $\alpha=0.5$~eV (dashed). (b) Frequencies below 300~T on a logarithmic scale for fields rotated from [0001] to [10$\bar1$0] (left) and to [2$\bar1\bar1$0] (right), for $\alpha=0$ (circles) and 0.5~eV (squares). Stars mark the measurements of Tanuma \textit{et al.}~\cite{tanuma70}. The shading marks tentative frequencies below 20~T. The dagger identifies the 22~T minimum near H for [10$\bar1$0]. It disappears on a finer contour mesh and is excluded from Table~\ref{tab:ybsoc}. The 22~T section for [0001] survives.}
\label{fig:yb}
\end{figure*}

With the same cutoff radii and a fully relativistic $4f^{14}$-core potential, we included spin--orbit coupling self-consistently for $\alpha=0$, 0.125, 0.25, and 0.5~eV at zero pressure and for $\alpha=0$ and 0.5~eV at 2 and 4~kbar (Table~\ref{tab:ybsoc}, Fig.~\ref{fig:yb}). Because the pockets are small compared with the spacing of the $36\times36\times20$ mesh, the calculations for $\alpha=0$ and 0.5~eV were repeated on the $54\times54\times30$ mesh (Appendix~\ref{app:checks}). The values at $\alpha=0.125$ and 0.25~eV are from the $36\times36\times20$ mesh.

Spin--orbit coupling splits the 6$p$-like states by an energy comparable to the band overlap [Fig.~\ref{fig:yb}(a)]. This makes assignments based on the scalar-relativistic frequencies uncertain. Without the shift the carrier number falls to 0.02--0.03 per cell. Along [0001] the orbits are a hole pocket of 10~T at H, an electron pocket of 284~T at K ($m_b=0.30$), and a hole orbit of 516~T ($m_b=0.85$); the last two are still two to three times too large. For basal-plane fields, spin--orbit coupling gives 27 and 58~T along [2$\bar1\bar1$0] and 18 and 69~T along [10$\bar1$0]. Only the smaller frequency in each pair is close to the measured 17--34 and 20~T, respectively. The 4--5~T features lie below our resolution [Fig.~\ref{fig:yb}(b)].

At $\alpha=0.5$~eV the H hole pocket gives 22~T ($m_b=0.04$) and the K electron pocket gives 161~T ($m_b=0.19$) for fields along [0001]. Near H the zone-2 hole sheet gives a minimum of 65~T in the AHL plane ($m_b=0.09$) and a maximum of 78~T on K--H. The measured frequencies are 34, 142, and 160~T. The zone-2 sheet also has minima of 8--9~T on K--H near $k_z=0.6\pi/c$, which we regard as tentative. At $\alpha=0.25$~eV the [0001] frequencies are 16, 39, 41, 201, and 882~T (Table~\ref{tab:ybsoc}). At $\alpha=0.125$~eV they are 8, 24, 238, and 714~T.

At $\alpha=0.125$~eV the lowest frequency along [2$\bar1\bar1$0] is at least 505~T. Along [10$\bar1$0] only the 76~T orbit remains below that frequency. The smallest frequency along either basal-plane symmetry direction is 135~T at 0.25~eV and exceeds 630~T at 0.5~eV. None of the sampled potentials reproduces both the small basal-plane frequencies and the [0001] spectrum.

\subsection{Pressure derivatives}\label{sec:ybp}

Slavin and Datars~\cite{slavin74} measured $dF/dP=-1.20\pm0.20$, $+0.30\pm0.03$, and $-0.78\pm0.10$~T/kbar for 35.4, 142.5, and 156.4~T, respectively. With spin--orbit coupling and $\alpha=0.5$~eV, the 22~T H orbit has the observed sign of the pressure derivative, but its frequency decreases by only 0.67~T/kbar. The 161~T orbit is closest to 156.4~T in frequency but increases by 0.90~T/kbar. Associating it with the 142.5~T orbit would give the right sign but leave the 156.4~T orbit unexplained. Neither the 65 nor the 78~T section supplies the missing frequency.

On the $54\times54\times30$ mesh the four [0001] frequencies are 20, 66, 74, and 165~T at 4~kbar. On the $36\times36\times20$ mesh, where 2~kbar was also calculated, the frequencies vary nearly linearly between 0 and 4~kbar. The calculation retains the hcp structure above the experimental transition at 2.15~kbar. In unshifted LDA with spin--orbit coupling ($36\times36\times20$ mesh) the 287~T section changes by $-0.5$~T/kbar below 2~kbar and $-5.4$~T/kbar between 2 and 4~kbar. Only the first interval is directly comparable with the hcp measurements.

For the basal-plane and oblique directions, the features of 4--15~T in unshifted LDA are below the nominal resolution of the orbit search. On the $36\times36\times20$ mesh they disappear on compression, so the calculation gives no initial slope for the measured 18~T branch~\cite{schirber81}. At $\alpha=0.5$~eV the H pocket at 40--50$^\circ$ (27--30~T) changes by $-2$\%/kbar, against $-16$\%/kbar measured for the 18~T orbit at 45$^\circ$. A candidate for the 770~T branch has a slope of $-1.0$ to $-1.2$\%/kbar and a mass of $0.57$--$0.61\,m_e$, but its frequency is 16--20\% too high. We find no convincing assignment for the 180~T orbit.

\begin{table*}[tbp]
\caption{hcp Yb with self-consistent spin--orbit coupling: orbits (T, below 1~kT, Kramers pairs counted once) at 0~kbar for three values of $\alpha$ (eV), on the $54\times54\times30$ mesh for $\alpha=0$ and 0.5~eV and on the $36\times36\times20$ mesh for $\alpha=0.25$~eV, and $dF/dP$ (T/kbar) of the [0001] orbits from 0 and 4~kbar ($\alpha=0$: $36\times36\times20$ mesh, for the 7, 287, and 510~T orbits of that mesh; $\alpha=0.5$~eV: for the 22, 65, 78, and 161~T orbits). 40--50$^\circ$: field rotated from [0001] toward [10$\bar1$0], i.e., in the (2$\bar1\bar1$0) plane. Entries below 20~T are tentative. The pressure measurements use slightly different zero-pressure frequencies from the earlier angular data. Experiment as in Table~\ref{tab:yb}, with the 18 and 180~T [2$\bar1\bar1$0] orbits and the 45$^\circ$ data of Schirber \textit{et al.}~\cite{schirber81}; the 40--50$^\circ$ $d\ln F/dP$ are for the 27--30, 652--658, and 891--926~T orbits (calculation) and the 18 and 770~T orbits (experiment).}
\label{tab:ybsoc}
\begin{ruledtabular}
\begin{tabular}{lcccc}
 & $\alpha=0$ & $\alpha=0.25$ & $\alpha=0.5$ & Expt. \\
\hline
{}[0001] & 10, 284, 516 & 16, 39, 41, 201, 882 & 8, 22, 65, 78, 161 & 34, 142, 160 \\
$dF/dP$ & $+1.1$, $-3.0$, $-12$ & & $-0.67$, $+0.23$, $-0.98$, $+0.90$ & $-1.2$, $+0.30$, $-0.78$ \\
{}[2$\bar1\bar1$0] & 5, 27, 58, 141, & 135, 597, 725, & 638, 713 & 17, 18, 24, 34, 180 \\
 & 214, 397, 487 & 798, 813 & & \\
{}[10$\bar1$0] & 4, 18, 69, 109, & 138, 685, & 631, 843 & 20 \\
 & 129, 437, 472 & 731, 751 & & \\
40--50$^\circ$ & 7--13, 26--33, 88--102, & 19--22, 53--63, & 6--14, 27--30, 90--113, & 18, 770 \\
 & 145--205, 356--368, 409--460 & 253--292, 554--560, 735--750 & 204--236, 652--658, 891--926 & \\
$d\ln F/dP$ (\%/kbar) & & & $-2.0$ to $-2.2$, $-0.6$, & $-16$, $-1.2$ \\
 & & & $-1.0$ to $-1.2$ & \\
\end{tabular}
\end{ruledtabular}
\end{table*}

\section{Praseodymium}\label{sec:pr}

In dhcp Pr, Irvine \textit{et al.} found frequencies between 50~T and 8~kT~\cite{irvine78}. Wulff \textit{et al.} measured areas and masses in three directions and compared them with a relativistic LMTO calculation that also keeps the 4$f$ electrons in the core~\cite{wulff88}. The measured masses exceed these band masses by factors of 4.4--7.8 along [0001] and 2.9--3.5 in the basal plane; Wulff \textit{et al.} attributed the enhancement to the coupling of the conduction electrons to crystal-field excitations (magnetic excitons) of the 4$f^2$ shell. Our static calculation gives only the band contribution to the masses, without this coupling.

Table~\ref{tab:pr} compares ten measured sections with candidate orbits of the four bands crossing $\EF$. Along [0001] the unshifted calculation gives only two distinct frequencies, 3.88 and 4.88~kT, near the observed triplet at 4.21, 4.41, and 4.61~kT. We assign 4.88~kT tentatively to the nearest member, 4.61~kT. The 7.44~kT branch lies between two calculated sections at 7.24 and 7.52~kT. Neither the 0.50~kT orbit along [0001] nor the 7.77 and 7.51~kT basal-plane orbits has a close counterpart. The small calculated pockets at 22--100~T overlap the range measured by Irvine \textit{et al.}~\cite{irvine78}.

At $\alpha=0.5$~eV three distinct sections at 4.47, 4.59, and 4.92~kT reproduce the [0001] triplet within 7\% when paired in order of frequency. A new 0.61~kT section appears. Along $a$ the calculated frequency falls from 0.81 to 0.57~kT, further below the measured 0.98~kT. The two largest basal-plane branches are still absent. Since even the number of candidate sections changes, a single rms comparison would depend on which assignments were retained.

With self-consistent spin--orbit coupling the unshifted 7.52~kT section moves to 7.43~kT, and the 1.17 and 3.23~kT basal-plane sections move to 1.22 and 3.17~kT. At $\alpha=0.5$~eV the smallest [0001] candidate moves from 0.61 to 0.42--0.44~kT.

For the 7.44~kT branch the measured mass of $7.1\,m_e$ exceeds the two unshifted band masses by factors of 4.0 and 5.3. Either assignment implies a large enhancement, consistent with the coupling to crystal-field excitations proposed in Ref.~\cite{wulff88}.

\begin{table*}[tbp]
\caption{dhcp Pr: measured frequencies $F$ (kT), masses $m^*$, and band masses $m_b$ implied by the enhancement factors of Wulff \textit{et al.}~\cite{wulff88}, compared with distinct candidate orbits in LDA and with $\alpha=0.5$~eV. The first $m_b$ column is inferred from the published theory, not measured. Dashes denote unassigned sections. $a$, $b$: [2$\bar1\bar1$0] and [10$\bar1$0].}
\label{tab:pr}
\begin{ruledtabular}
\begin{tabular}{lccccccc}
 & \multicolumn{3}{c}{Ref.~\cite{wulff88}} & \multicolumn{2}{c}{LDA} & \multicolumn{2}{c}{$\alpha=0.5$~eV} \\
$\mathbf B$ & $F$ & $m^*$ & $m_b$ & $F$ & $m_b$ & $F$ & $m_b$ \\
\hline
$c$ & 0.50 & 2.0 & 0.26 & --- & --- & 0.61 & 0.84 \\
$c$ & 4.21 & 4.2 & 0.70 & 3.88 & 1.15 & 4.47 & 1.02 \\
$c$ & 4.41 & 3.9 & 0.70 & --- & --- & 4.59 & 1.45 \\
$c$ & 4.61 & 3.7 & 0.84 & 4.88 & 0.89 & 4.92 & 0.91 \\
$c$ & 7.44 & 7.1 & 1.34 & 7.24, 7.52 & 1.34, 1.76 & 7.59 & 1.39 \\
$a$ & 0.98 & 2.2 & 0.73 & 0.81 & 1.04 & 0.57 & 3.55 \\
$a$ & 1.27 & 2.5 & 0.86 & 1.17 & 0.90 & 1.45 & 0.96 \\
$a$ & 7.77 & 4.0 & 1.18 & --- & --- & --- & --- \\
$b$ & 3.20 & 2.6 & 0.81 & 3.23 & 0.73 & 2.99 & 0.68 \\
$b$ & 7.51 & 5.0 & 1.43 & --- & --- & --- & --- \\
\end{tabular}
\end{ruledtabular}
\end{table*}

\section{Predictions for Dy, Ho, Er, and Tm}\label{sec:dytm}

For Dy, Ho, Er, and Tm we calculated collinear ferromagnetic reference states on the hcp lattice with the Hund's-rule $4f$ spin densities of Table~\ref{tab:pp}, for $\alpha=0$ and 0.5~eV. Spin--orbit coupling is omitted, so the bands do not depend on the direction of the magnetization ([0001] serves only as the spin quantization axis), and the field direction enters only through the plane of the cyclotron orbit. At low temperature Dy is ferromagnetic with an orthorhombic distortion, whereas Ho, Er, and Tm have noncollinear or modulated magnetic structures. A comparison with these reference states requires a field strong enough to align the moments, which depends on the metal and the field direction. The reference states contain no magnetic superzone gaps and no anisotropy of the $4f$ orbital moment.

\begin{figure*}[tbp]
\includegraphics[width=\textwidth]{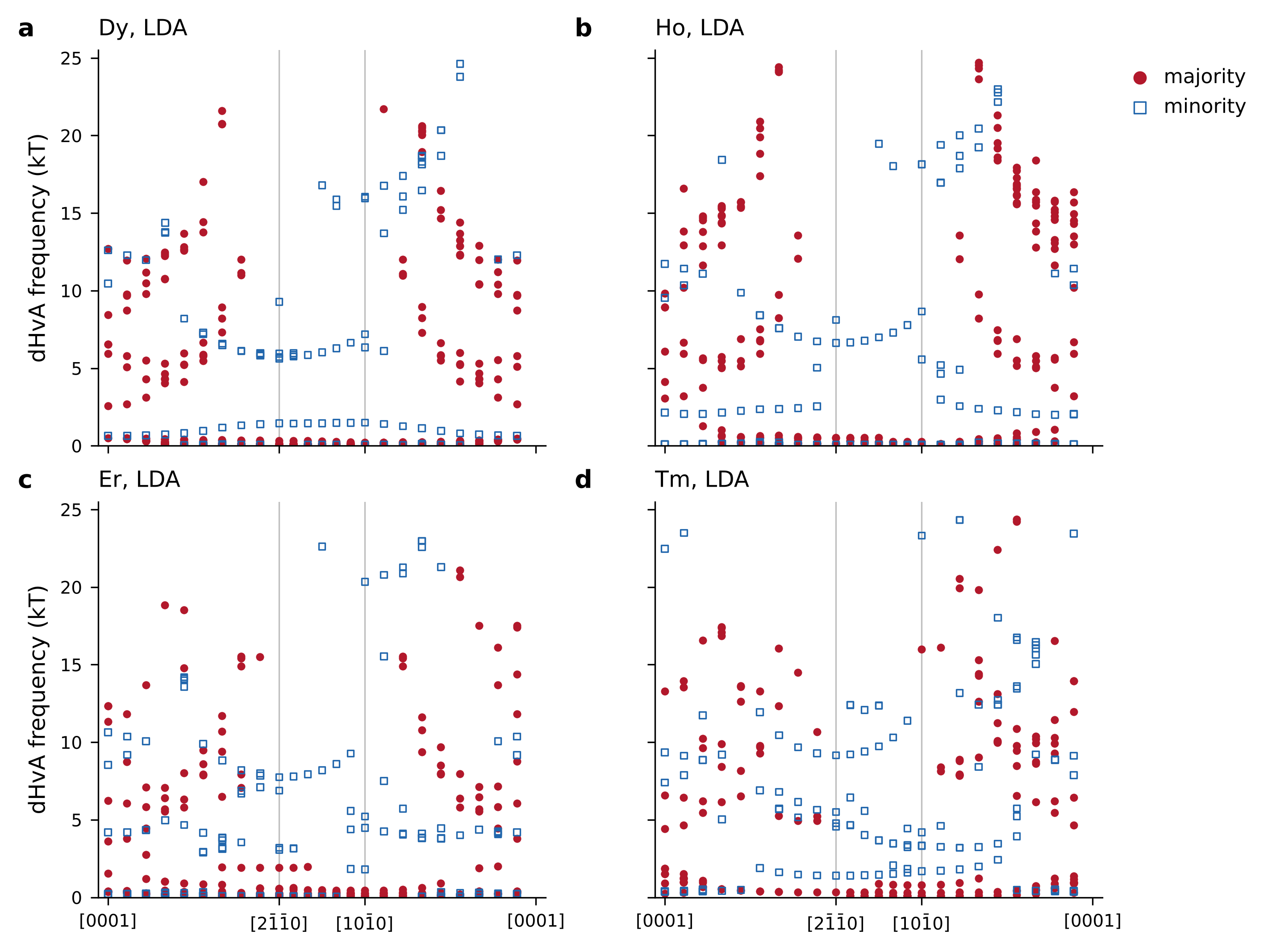}
\caption{Angular dependence of the predicted dHvA frequencies in field-aligned hcp (a) Dy, (b) Ho, (c) Er, and (d) Tm. The calculation uses collinear LDA ($\alpha=0$) with the $4f$ spin density in the core. The field rotates from [0001] to [2$\bar1\bar1$0], through the basal plane to [10$\bar1$0], and back to [0001]. The vertical lines bound the basal-plane segment, drawn at 1.5 times the angular scale of the other segments. Filled circles and open squares denote majority and minority orbits traced by band index. The plotted range is 0.05--25~kT.}
\label{fig:dytm}
\end{figure*}

\begin{table*}[tbp]
\caption{Predicted orbits (kT) of ferromagnetic hcp Dy, Ho, Er, and Tm (collinear LDA, no spin--orbit coupling) and the conduction-electron moment $m_v$ ($\mu_\mathrm{B}$ per atom) in LDA and with $\alpha=0.5$~eV. M$\downarrow$: the minority orbit through M for $\mathbf B\parallel[2\bar1\bar1 0]$ (band mass in parentheses), which in Tb is the 5.0~kT orbit of Sec.~\ref{sec:tb} and in Gd corresponds to the measured 4.5~kT orbit~\cite{mattocks77}. [0001]: orbits above 1~kT, majority / minority.}
\label{tab:dytm}
\begin{ruledtabular}
\begin{tabular}{lccccl}
 & $m_v$ (LDA) & $m_v$ ($\alpha=0.5$) & M$\downarrow$ (LDA) & M$\downarrow$ ($\alpha=0.5$) & [0001] (LDA): majority / minority \\
\hline
Tb & 0.68 & 0.68 & 5.00 (1.61) & 5.04 (1.58) & 2.05, 4.65, 5.66, 7.11, 10.19 / 13.2--13.5 \\
Dy & 0.61 & 0.62 & 5.73 (1.67) & 5.63 (1.64) & 2.56, 5.94, 6.54, 8.44, 12.71 / 10.46, 12.61 \\
Ho & 0.52 & 0.55 & 6.64 (1.76) & 6.27 (1.70) & 3.06, 4.12, 6.08, 8.94, 9.81 / 2.16, 9.54, 11.74 \\
Er & 0.41 & 0.43 & 7.75 (1.87) & 7.04 (1.86) & 1.55, 3.61, 6.22, 11.33, 12.34 / 4.21, 8.55, 10.65 \\
Tm & 0.23 & 0.28 & 9.17 (1.93) & 8.40 (1.97) & 1.52, 1.87, 4.42, 6.58, 13.28 / 7.41, 9.37, 22.48 \\
\end{tabular}
\end{ruledtabular}
\end{table*}

The conduction-electron moment per atom falls from $0.68\muB$ in Tb to 0.61, 0.52, 0.41, and $0.23\muB$ in Dy, Ho, Er, and Tm (Table~\ref{tab:dytm}), roughly in proportion to the 4$f$ spin $S$ (0.23--0.27$\muB$ per unit of $S$); the shift $\alpha=0.5$~eV changes it by at most $0.05\muB$.

The minority sheets approach the shape found in Y as the exchange splitting decreases (Appendix~\ref{app:atlas}). The section through M accounts for the 5~kT branches in Tb and a sequence of larger orbits in Dy through Tm (Fig.~\ref{fig:dytm}). For $\mathbf B\parallel[2\bar1\bar1 0]$ its orbit through M grows from 5.00~kT in Tb to 5.73, 6.64, 7.75, and 9.17~kT in Dy, Ho, Er, and Tm, with band masses of 1.6--1.9; $\alpha=0.5$~eV lowers the Dy--Tm frequencies by 2--9\% without changing their order. The M section grows as the $4f$ spin decreases. The lattice and atomic potentials also vary across the series, so this orbit alone cannot determine the exchange splitting.

\section{Discussion}

\begin{table}[tbp]
\caption{Frequency errors $\sigma$ at $\alpha=0$ (with spin--orbit coupling for Y and Lu, collinear for Gd) and at the best $\alpha$; the shift at which the calculated topology changes; and the potential $\alpha_b$ at which single orbits match experiment. Values beyond a topology change refer only to the indicated branch. Values outside the sampled range are extrapolations.}
\label{tab:sum}\setlength{\tabcolsep}{2pt}\footnotesize
\begin{ruledtabular}
\begin{tabular}{lccc}
 & Y & Lu & Gd \\
\hline
$\sigma$, $\alpha=0$ & 25\% & 32\% & 16\% \\
best $\alpha$ (eV) & 0.6 & 0.4 & 0.4--0.5 \\
$\sigma$, best $\alpha$ & 10\% & 14\% & 7.6\% \\
limit (eV) & 0.7 ($\kappa'$) & 0.5 ($\varepsilon$) & 0.6\footnotemark[1] \\
$\alpha_b$, $\Gamma$ sections & $\alpha$: 0.75 & $\gamma$: $\gtrsim$0.6 & A: 0.47, I: $\approx$0.9 \\
$\alpha_b$, M sections & $\eta$: 0.62 & $\eta$: 0.53 & E: 0.45 \\
$\alpha_b$, H pockets & $\delta_{1,2,3}$: 0.64--0.82 & $\alpha$: $\gtrsim$0.6 & \\
$\alpha_b$, AHL face & $\varepsilon_3$ (L): 0.35 & $\varepsilon$ (L): 0.36 & J (A): 0.72 \\
$\alpha_b$, neck B & & & 0.17 \\
no fit at $\alpha>0$ & $\beta$, $\zeta$, $\kappa'$, $\varepsilon_{m,2}$ & $\beta$, $\zeta$ ($\le0$) & --- \\
$m^*/m_b$ & 0.98--1.72 & 0.77--1.65 & 1.37--1.66 \\
thermal $m/m_b$ & 1.74~\cite{mattocks78} & 2.0~\cite{johanson84} & 3.0--3.2~\cite{sondhelm85} \\
\end{tabular}
\end{ruledtabular}
\footnotetext[1]{An additional majority band crosses $\EF$.}
\end{table}

\begin{table*}[tbp]
\caption{Effect of the $d$ potential on the calculated pressure slopes in Gd and frequencies in Sc, Tb, Yb, and Pr. The third column lists the observations that favor each potential. The last column gives the remaining discrepancies. No unique potential follows for Pr.}
\label{tab:sum2}
\begin{ruledtabular}
\begin{tabular}{lcll}
System & $\alpha$ (eV) & Main observation & Limitation \\
\hline
Gd under pressure & 0.5 & Slopes of A and G close to experiment & B worsens; N shrinks at 60\% of the measured rate \\
Sc & 0.6--0.9 & $\eta$ improves, $\alpha$ absent at 0.9~eV & H pockets remain, L pockets appear \\
Tb & 0 & Two sections near 5~kT & Triplet unresolved, shift merges extrema \\
Yb & 0.5 & 161~T orbit; sign of the H-pocket slope & H pocket 22 against 34~T; wrong slope of 161~T \\
Pr & --- & Shift gives three [0001] sections & Two largest basal-plane orbits absent \\
\end{tabular}
\end{ruledtabular}
\end{table*}

\label{sec:constraints}The response of each orbit to the potential (Tables~\ref{tab:sum} and \ref{tab:sum2}) depends on how its band moves relative to the chemical potential at fixed electron count. A state with less $d$ weight than the Fermi-surface average can move down relative to $\EF$ even when the applied potential is positive. In Y and Lu the same shift shrinks the central hole section and enlarges the M section $\eta$, both toward experiment. In Gd the two extremal frequencies of the unshifted M pocket already bracket the measured value.

The excess central area in Y shows that the discrepancy can arise without a $4f$ shell. In Gd, $4f$ hybridization may still contribute. In the valence-$4f$ calculation I rises from 5.71 to 6.18~kT, but A increases as well.

Even within one metal the best potential varies among orbits. The L sections $\varepsilon_3$ of Y and $\varepsilon$ of Lu favor about 0.35~eV. The small H pockets of Y, which lie on the same AHL face, still shrink toward their measured sizes at 0.7~eV. A correction that depends only on $k_z$ cannot fit both.

For Y we tested whether orbital dependence alone could account for these differences. We fitted separate shifts, constant throughout the zone, for the three classes of $d$ orbitals at an hcp site, $z^2$, $(xz,yz)$, and $(xy,x^2-y^2)$. The bands at $\alpha=0.6$~eV were shifted to first order, $E'_{n\mathbf k}=E_{n\mathbf k}+\sum_C\delta_C\,w^C_{n\mathbf k}$, where $w^C_{n\mathbf k}$ are the class weights from the projections on the L\"owdin orbitals. We readjusted $\EF$ to conserve the electron count. For an additional uniform shift of $+0.1$~eV, the first-order frequencies agree with the self-consistent results at $\alpha=0.7$~eV to within about 2\%.

The fitted potentials are 0.74~eV for $z^2$, 0.52~eV for $(xz,yz)$, and 0.87~eV for $(xy,x^2-y^2)$. The rms error for the eleven branches identified at $\alpha=0.6$~eV falls from 12.4\% to 8.8\%. The webbing orbits improve most ($\varepsilon_m$ from $-21$ to $-8$\%, $\kappa'$ from $-18$ to $-11$\%), but the webbing orbit $\varepsilon_2$ and the zone-4 L section $\varepsilon_3$ stay 16 and 12\% too small. The largest additional shift in this fit, 0.27~eV, exceeds the 0.1~eV uniform perturbation used for the check. Near band crossings, where the first-order treatment fails, the fitted residuals are least reliable.

A local self-energy can shift different parts of the same sheet by different amounts. For a static correction $\Delta\Sigma_{mm'}(0)$ at zero frequency, let $c_{mn}(\mathbf k)$ denote the amplitude of orbital $m$ in a nondegenerate band state $n$ in an orthonormal basis. To first order the band energy relative to the chemical potential changes by
\begin{equation}
 \Delta\xi_{n\mathbf k}=\sum_{mm'} c^*_{mn}(\mathbf k)
 \Delta\Sigma_{mm'}(0)c_{m'n}(\mathbf k)-\Delta\mu ,
\label{eq:dxi}
\end{equation}
where $\Delta\mu$ is the chemical-potential shift that preserves the electron count. The $\mathbf k$ dependence enters through the orbital amplitudes. The residual errors after fitting the three $d$ potentials could arise from shifts of the $s$ and $p$ levels, changes in hybridization, or a nonlocal self-energy. The measured areas alone cannot separate these contributions.

In Y, Lu, and Gd the average cyclotron mass enhancement is smaller than the enhancement derived from the specific heat (Table~\ref{tab:sum}). The specific heat weights the full density of states, including heavy sheets that may be difficult to observe in oscillations, and the published enhancements~\cite{mattocks78,johanson84,sondhelm85} depend on the band density of states used to derive them. Similar cyclotron mass enhancements in the three metals need not have the same microscopic origin.

Replacing the room-temperature lattice parameters of Gd by the 106~K values changes the frequencies by up to 3\%. Strain can have a larger effect on thin webbing and small pockets.

For the smallest pockets, interpolation is sensitive to the spacing of the band mesh. A circular 18~T orbit has a radius of $0.023~\text{\AA}^{-1}$, less than the basal-plane spacing of the $36\times36\times20$ Yb mesh (Appendix~\ref{app:checks}).

\section{Atomic excitation energies and the relative position of the $d$ and $sp$ bands}\label{sec:atom}

The dHvA measurements constrain the relative band shifts at the Fermi surface. We now estimate the $d$ potential independently from the error in the free-atom $d\to p$ excitation energy and test it against the measured frequencies.

\subsection{Atomic calculations}

We use spin-polarized all-electron calculations with spherical occupations and the same Perdew--Zunger LDA as for the metals~\cite{pz81}. We include scalar-relativistic effects through the spin-free exact two-component one-electron Hamiltonian~\cite{kutzelnigg05}. The orbitals are expanded in the relativistic quadruple-zeta basis sets of Dyall and co-workers~\cite{dyall07,gomes10} (for Sc, the 3$d$ set of the same series); the one-electron integrals and the functional are taken from PySCF~\cite{pyscf20}, and the density and potential are evaluated on a logarithmic radial grid. With a triple-zeta basis the excitation energies change by at most 3~meV for $d\to p$ and 9~meV for $s\to d$.

We consider the ground configuration $d^1s^2$ and the excited configurations $s^2p^1$ and $d^2s^1$, where $d$, $s$, $p$ denote 3$d$, 4$s$, 4$p$ in Sc, 4$d$, 5$s$, 5$p$ in Y, and 5$d$, 6$s$, 6$p$ in Lu and Gd. Each configuration is calculated with the spin of its lowest term, $^2D$, $^2P^\circ$, and $^4F$; in Gd the 4$f^7$ shell is parallel to the valence spin, and the terms are $^9D^\circ$, $^9P$, and $^{11}F^\circ$. For each configuration we take the experimental energy of the selected term to be the $(2J+1)$-weighted centroid of its levels in the NIST Atomic Spectra Database~\cite{nistasd}. We subtract the centroid of the ground term in forming each excitation energy. For an isolated $LS$ term the centroid removes the first-order spin--orbit splitting. Term mixing and higher-order relativistic effects can still shift the centroid.

Let $\Delta E_{dp}$ be the energy of $s^2p^1$ and $\Delta E_{sd}$ that of $d^2s^1$, both measured from $d^1s^2$. We define
\begin{equation}
\begin{split}
\alpha_{dp}&=\Delta E^{\mathrm{LDA}}_{dp}-\Delta E^{\mathrm{exp}}_{dp},\\
\alpha_{sd}&=\Delta E^{\mathrm{exp}}_{sd}-\Delta E^{\mathrm{LDA}}_{sd}.
\end{split}
\label{eq:aatom}
\end{equation}
The signs in Eq.~(\ref{eq:aatom}) follow from the occupation dependence of the energy in Eq.~(\ref{eq:alpha2}). For an isolated atom, first take $N_d$ to count electrons in the specified $d$ shell. Adding $\alpha N_d$ shifts the energies of $d^1s^2$, $s^2p^1$, and $d^2s^1$ by $\alpha$, zero, and $2\alpha$, respectively. At fixed integer occupations the corrected excitation energies are
\begin{equation}
\begin{split}
\Delta E_{dp}(\alpha)&=\Delta E_{dp}^{\mathrm{LDA}}-\alpha,\\
\Delta E_{sd}(\alpha)&=\Delta E_{sd}^{\mathrm{LDA}}+\alpha .
\end{split}
\label{eq:atomicshift}
\end{equation}
Each potential in Eq.~(\ref{eq:aatom}) reproduces one measured excitation in this model. A positive correction raises the energy of configurations with more $d$ electrons.

\begin{table}[tbp]
\caption{LDA and measured excitation energies (eV) of the free atoms from $d^1s^2$ to $s^2p^1$ ($\Delta E_{dp}$) and to $d^2s^1$ ($\Delta E_{sd}$), the corrections of Eq.~(\ref{eq:aatom}) (computed before rounding), and $\alpha_{dp}$ with PBE. Last row: the potential favored by the dHvA frequencies (Table~\ref{tab:sum} and Sec.~\ref{sec:sc}).}
\label{tab:atom}
\begin{ruledtabular}
\begin{tabular}{lcccc}
 & Sc & Y & Lu & Gd \\
\hline
$\Delta E^{\mathrm{LDA}}_{dp}$ & 3.68 & 1.89 & 1.08 & 2.16 \\
$\Delta E^{\mathrm{exp}}_{dp}$ & 2.32 & 1.33 & 0.64 & 1.69 \\
$\alpha_{dp}$ & 1.36 & 0.56 & 0.44 & 0.47 \\
$\Delta E^{\mathrm{LDA}}_{sd}$ & 0.82 & 1.06 & 2.17 & 0.72 \\
$\Delta E^{\mathrm{exp}}_{sd}$ & 1.43 & 1.36 & 2.36 & 0.82 \\
$\alpha_{sd}$ & 0.61 & 0.30 & 0.18 & 0.10 \\
$\alpha_{dp}$ (PBE) & 1.16 & 0.44 & 0.27 & 0.33 \\
\hline
$\alpha$ from dHvA & 0.6--0.9 & 0.6 & 0.4 & 0.4--0.5 \\
\end{tabular}
\end{ruledtabular}
\end{table}

In all four atoms LDA overestimates the energy required to transfer a $d$ electron to the $p$ shell and underestimates the cost of transferring an $s$ electron to the $d$ shell (Table~\ref{tab:atom}). In Y, Lu, and Gd the $d\to p$ corrections, 0.56, 0.44, and 0.47~eV, are close to the potentials favored by the frequencies, 0.6, 0.4, and 0.4--0.5~eV. The $s\to d$ corrections of these atoms are smaller, 0.10--0.30~eV. In Sc both are larger, 1.36 and 0.61~eV, and only the $s\to d$ value lies in the range favored by the $\eta$ orbit.

\subsection{Choice of the atomic excitation}

To determine which part of an atomic excitation energy can be represented by an orbital shift, we write the error in the energy of configuration $C$ as
\begin{equation}
 E^{\mathrm{exp}}(C)-E^{\mathrm{LDA}}(C)
 = \sum_{\ell=s,p,d}\delta_\ell N_\ell(C)+R(C),
 \label{eq:atomicres}
\end{equation}
where $\delta_\ell$ is a configuration-independent correction per electron in shell $\ell$, and $R(C)$ contains the remaining contributions. Only energy differences enter. Denoting the configurations $d^1s^2$, $s^2p^1$, and $d^2s^1$ by $C_0$, $C_p$, and $C_d$, respectively, gives
\begin{equation}
\begin{split}
\alpha_{dp}&=\delta_d-\delta_p+R(C_0)-R(C_p),\\
\alpha_{sd}&=\delta_d-\delta_s+R(C_d)-R(C_0).
\end{split}
\label{eq:atomicerrors}
\end{equation}
The two excitation energies cannot separately determine the orbital shifts and the configuration-dependent errors.

If the residual terms cancel in the difference, $\alpha_{dp}-\alpha_{sd}=\delta_s-\delta_p$. In this limit the LDA $p$ level lies too high relative to the $s$ level by 0.26~eV in Y and Lu, 0.37~eV in Gd, and 0.75~eV in Sc. In general the difference also contains $2R(C_0)-R(C_p)-R(C_d)$.

Janak's theorem~\cite{janak78} relates the derivative of the energy with respect to an occupation to the corresponding eigenvalue. A finite transfer requires integrating the eigenvalue difference along the occupation path. Even if the integral is approximated by its midpoint value, the two paths sample different $d$ occupations, 0.5 and 1.5. The $d$ contributions need not cancel.

The $d\to p$ excitation preserves the closed $s^2$ shell, the $4f$ occupation, and the total spin. In Gd it connects the $^9D^\circ$ and $^9P$ terms with the same $4f^7$ core. The $s\to d$ excitation adds a second electron to the $d$ shell and changes the spin multiplicity. Its energy also depends on the interaction between the two $d$ electrons. These differences motivate the use of $\alpha_{dp}$ for the relative $d$ and $p$ energies. Errors in radial relaxation and in the difference between $4f$--$5d$ and $4f$--$6p$ exchange can still enter $\alpha_{dp}$ in Gd.

In Gd the bands forming A and I have little $s$ character at their Fermi crossings (Sec.~\ref{sec:gdfreq}). The contrast between their $p$ and $d$ weights makes their relative displacement particularly sensitive to a $d$--$p$ correction. We use the same excitation in Y, Lu, and Sc to test its range of applicability.

Gunnarsson and Jones traced errors of this kind in the $s\to d$ energies of 3$d$ atoms to the local approximation for the exchange energy, which does not account for the angular and nodal structure of the orbitals and does not distinguish properly between $s$, $p$, and $d$ electrons~\cite{gunnarsson85}. Sc, whose 3$d$ orbital has no radial node, has the largest corrections in Table~\ref{tab:atom}, consistent with this explanation. In Y, Lu, and Gd, the local exchange energy alone gives $d\to p$ errors of only 0.08--0.19~eV but $s\to d$ deficits of 0.65--0.81~eV. In the same three atoms PBE reduces $\alpha_{dp}$ by 0.12--0.17~eV and increases $\alpha_{sd}$ by 0.12--0.15~eV. Separating the errors into exchange and correlation parts would require the exact exchange energies for the same configurations, which we have not calculated.

\subsection{Transfer to the metals}

We assume that the dominant error measured by $\alpha_{dp}$ is local to the atom and changes little when the atom forms a metal. We represent it by the same linear occupation term as in Eq.~(\ref{eq:atomicshift}), now with the projected occupation $N_d=\sum_{I\sigma}\mathrm{Tr}\,\mathbf n^{I\sigma}$ of Eq.~(\ref{eq:alpha2}). Varying this energy with respect to the one-electron density matrix at fixed projectors gives the potential of Eq.~(\ref{eq:alpha}). Only the $d$ states receive an explicit shift. This choice leaves the relative $s$ and $p$ energies uncorrected by the applied potential.

To compare the projected occupation with the integer shell count, consider two stationary atomic configurations subject to the same projector potential. Their excitation energy varies as
\begin{equation}
 \frac{d\Delta E_{dp}(\alpha)}{d\alpha}
 =N_d(C_p;\alpha)-N_d(C_0;\alpha).
 \label{eq:atomicprojector}
\end{equation}
The right-hand side is $-1$ for the integer shell count. With a fixed radial projector the projected charge can differ from the shell count, even in the atom. Using $\alpha_{dp}$ unchanged assumes that the projected occupation difference is close to one in magnitude. The all-electron excitation energies alone do not test this assumption.

In the metal we allow the density, the Hartree and exchange--correlation potentials, and the chemical potential to respond self-consistently. We introduce no fitted screening factor.

For a smooth extremal orbit $b$, define $g_{n\mathbf k}=d\epsilon_{n\mathbf k}/d\alpha$. At zero temperature and fixed electron count, $d\mu/d\alpha=\langle g\rangle_F$, the density-of-states weighted average over all Fermi sheets. The displacement of the section along the field makes no first-order contribution because its area is stationary. Integrating the normal displacement of the contour in its plane and using the signed mass in Eq.~(\ref{eq:dFdE}) gives
\begin{equation}
 \frac{dF_b}{d\alpha}=-\frac{m_b}{\hbar e}
 \left(\langle g\rangle_b-\langle g\rangle_F\right),
 \label{eq:orbitresponse}
\end{equation}
where the orbit average has weight $d\ell/|\mathbf v_\perp|$, with $\mathbf v_\perp$ the band velocity projected onto the orbit plane. At fixed density $g_{n\mathbf k}=w^d_{n\mathbf k}$ for an isolated band. In a self-consistent calculation $g$ also includes the induced potential. Two hole sections respond in opposite directions when their orbit averages lie on opposite sides of the Fermi-surface average. This relation applies while the orbit retains its identity.

The collinear Gd frequencies provide a check on the sign and scale of this response. Between 0 and 0.3~eV the slopes of A and I are $-2.10$ and $+1.13$~kT/eV (Table~\ref{tab:gdscan}). With the unshifted hole masses $-0.78\,m_e$ and $-1.24\,m_e$ (Table~\ref{tab:gdmass}), Eq.~(\ref{eq:orbitresponse}) gives $\langle g\rangle_b-\langle g\rangle_F$ of about $-0.31$ for A and $+0.11$ for I. The chemical-potential shift cancels in the difference, $\langle g\rangle_{\mathrm I}-\langle g\rangle_{\mathrm A}\simeq0.42$. These estimates use finite differences and neglect the variation of the masses over this interval.

The $d$ weights at the Fermi crossings of the Gd bands forming I and A differ by 0.40. At fixed wave vector and density, the first-order estimate for the increase in their separation is $0.40\,\alpha$. For $\alpha=0.3$, 0.4, and 0.5~eV this gives 0.12, 0.16, and 0.20~eV. The self-consistent increases in $\Delta$ are 0.11, 0.15, and 0.20~eV (Table~\ref{tab:gdscan}). The tabulated separations are evaluated at Fermi crossings that can move with $\alpha$, so the close agreement does not isolate screening at fixed $\mathbf k$.

The orbit areas give a second estimate of the energy scale. In collinear LDA the displacements required for A and I differ by about 0.26~eV (Fig.~\ref{fig:need}). Equating this difference to $0.40\,\alpha$ gives $\alpha\simeq0.65$~eV. The atomic value of 0.471~eV gives $0.40\times0.471\simeq0.19$~eV, about 72\% of the inferred difference. This estimate uses the crossing weights rather than the full orbit averages in Eq.~(\ref{eq:orbitresponse}).

Table~\ref{tab:atomsolid} gives the frequencies calculated at $\alpha=\alpha_{dp}$ with the lattices, meshes, and orbit search of Sec.~\ref{sec:method}.

\begin{table*}[tbp]
\caption{dHvA frequencies (kT; deviation from experiment in \% in parentheses) of Y, Lu, and Gd with self-consistent spin--orbit coupling and the atomic potential $\alpha=\alpha_{dp}$ of Table~\ref{tab:atom}. Orbits and experiment as in Tables~\ref{tab:y}, \ref{tab:lu}, and \ref{tab:gd}; for Gd, $\mathbf M\parallel[0001]$ and E is the midpoint of the M-pocket orbits. ---: not found. $\sigma$ over the nine branches of Table~\ref{tab:y}, the eight of Table~\ref{tab:lu}, and the five of Table~\ref{tab:gd}.}
\label{tab:atomsolid}
\begin{ruledtabular}
\begin{tabular}{lcclcclcc}
\multicolumn{3}{c}{Y, $\alpha=0.559$~eV} & \multicolumn{3}{c}{Lu, $\alpha=0.440$~eV} & \multicolumn{3}{c}{Gd, $\alpha=0.471$~eV} \\
orbit & $F_{\mathrm{exp}}$ & $F$ & orbit & $F_{\mathrm{exp}}$ & $F$ & branch & $F_{\mathrm{exp}}$ & $F$ \\
\hline
$\alpha$ & 5.65 & 6.281 (+11) & $\alpha$ & 0.374 & 0.414 (+11) & A & 4.0 & 4.16 (+4) \\
$\beta$ & 4.89 & 5.245 (+7) & $\beta$ & 0.636 & 0.512 ($-20$) & B & 1.35 & 1.15 ($-15$) \\
$\delta_1$ & 0.322 & 0.361 (+12) & $\gamma$ & 3.554 & 4.408 (+24) & I & 6.9 & 6.18 ($-10$) \\
$\delta_2$ & 0.398 & 0.411 (+3) & $\delta$ & 16.834 & 17.449 (+4) & J & 2.51 & 2.29 ($-9$) \\
$\delta_3$ & 0.466 & 0.515 (+11) & $\eta$ & 4.265 & 4.120 ($-3$) & E & 4.5 & 4.30 ($-4$) \\
$\zeta$ & 10.4 & 10.927 (+5) & $\theta$ & 11.223 & 11.617 (+4) & & & \\
$\kappa'$ & 4.07 & 3.315 ($-19$) & $\varepsilon$ & 1.122 & 0.899 ($-20$) & & & \\
$\eta$ & 3.62 & 3.520 ($-3$) & $\zeta$ & 3.180 & 2.851 ($-10$) & & & \\
$\varepsilon_m$ & 1.75 & --- & & & & & & \\
$\varepsilon_2$ & 2.15 & 1.698 ($-21$) & & & & & & \\
$\varepsilon_3$ & 2.85 & 2.604 ($-9$) & & & & & & \\
\hline
$\sigma$ (\%) & & 10.5 & & & 14.2 & & & 9.4 \\
\end{tabular}
\end{ruledtabular}
\end{table*}

The atomic potentials give rms errors of 10.5\% in Y, 14.2\% in Lu, and 9.4\% in Gd, close to the respective minima in the spin--orbit calculations. In Y the webbing sections remain too small and, as at 0.5~eV, the shallow $\varepsilon_m$ minimum is missing. In Lu the L section survives at 0.44~eV but is 20\% too small. Its large band mass ($6.2\,m_e$) reflects the proximity to a change of connectivity. In Gd the largest residual errors are again in B, I, and J (Sec.~\ref{sec:gdsoc}).

The atomic values of Y, Lu, and Gd lie within 0.12~eV of each other, and the rms errors in Y and Gd vary little over this range. Linear interpolation of the Y frequencies in Table~\ref{tab:y} gives rms errors of 12.8\% and 12.1\% at the atomic potentials of Lu and Gd, respectively, compared with 10.5\% at the Y potential. In Gd with spin--orbit coupling, $\sigma$ changes by 0.2 percentage points between 0.4 and 0.5~eV (Table~\ref{tab:gd}). In Lu a common potential of 0.5~eV would remove the observed L orbit.

\begin{table}[tbp]
\caption{Rms relative frequency errors (\%) from the rounded frequencies in Tables~\ref{tab:y}, \ref{tab:lu}, \ref{tab:gd}, and \ref{tab:atomsolid}. The last column weights each orbit equally. All columns include spin--orbit coupling. For Gd the unshifted calculation uses one diagonalization with spin--orbit coupling, whereas the shifted calculations include it self-consistently. For E we use the midpoint when a range is given.}
\label{tab:pooled}
\begin{ruledtabular}
\begin{tabular}{lrrrr}
Potential & Y (9) & Lu (8) & Gd (5) & All (22)\\
\hline
Zero & 25.24 & 32.33 & 16.04 & 26.44\\
Common 0.4~eV & 13.72 & 14.08 & 9.48 & 13.02\\
Atomic $\alpha_{dp}$ & 10.52 & 14.19 & 9.39 & 11.77\\
Separate scans & 10.06 & 14.08 & 9.48 & 11.57\\
\end{tabular}
\end{ruledtabular}
\end{table}

For a common comparison, we use nine orbits of Y, eight of Lu, and five of Gd throughout (Table~\ref{tab:pooled}). The Y branches $\kappa'$ and $\varepsilon_m$ are absent at some sampled potentials and are excluded from every rms value in this table. The last row gives the minima over the original spin--orbit scans, at 0.6~eV for Y and 0.4~eV for Lu and Gd. Small differences from the individual tables reflect rounding of the frequencies.

The atomic potentials reduce the combined rms error from 26.4\% to 11.8\%, compared with 11.6\% for the separate scans. The absolute relative error decreases for 16 of the 22 orbits. In Gd the largest gain comes from A and I. For B, J, and E together the rms error increases from 9.6\% to 10.3\%. A common potential of 0.4~eV already reduces the combined error to 13.0\%. The data constrain the scale of the correction more closely than its variation among the three metals.

\subsection{Scandium and the heavy rare earths}

In Sc the two atomic estimates differ by a factor of two. We repeated the scalar-relativistic calculations of Sec.~\ref{sec:sc} with both. At $\alpha_{sd}=0.61$~eV the frequencies are those found at 0.6~eV: $\gamma$ is 1.4\% too large and $\eta$ 3.5\% too small.

At $\alpha_{dp}=1.36$~eV the third band at $\Gamma$ lies 0.31~eV below $\EF$ and the degenerate level at H 8~meV above it, so that the $\alpha$ post and the $\delta$ pockets disappear, as Schirber \textit{et al.} proposed~\cite{schirber83}. At this potential, the measured $\eta$ orbit has no calculated counterpart. Within 10$^\circ$ of [2$\bar1\bar1$0], the largest fourth-band orbit is 1.6~kT. In addition $\gamma$ is 6.8\% too large, and third-band sections of 13--16~kT centered at A appear in the basal-plane directions, together with fourth-band sections of 1.9--2.7~kT at and near L for $\mathbf B\parallel[0001]$; none of these was observed. The $d\to p$ correction is too large for Sc, whereas the $s\to d$ correction is compatible with the frequencies.

For Tb--Tm the ground configuration of the atom is $4f^{n+1}6s^2$, and the levels of $4f^n5d6s^2$ and $4f^n6s^26p$ above it are only partly identified, so the term centroids used above cannot be formed.

In Er and Tm these levels are classified in $jj$ coupling, and all levels of the 5$d$ and 6$p$ subconfigurations built on the lowest level of the $4f^n$ shell are known~\cite{nistasd}. Their centroids give $\alpha_{dp}=0.47$~eV for Er and 0.43~eV for Tm. The lowest components 5$d_{3/2}$ and 6$p_{1/2}$ alone give 0.53 and 0.51~eV; in Lu the corresponding choice, $^2D_{3/2}$ and $^2P^\circ_{1/2}$ instead of the centroids, raises $\alpha_{dp}$ from 0.44 to 0.57~eV. Within this uncertainty, the atomic values of Er and Tm agree with the 0.5~eV used for the predictions of Sec.~\ref{sec:dytm}.

\section{Conclusions}

The opposite errors in the two central majority hole sections of Gd cannot both be corrected by a rigid shift of the majority bands. Raising the $d$ states relative to the $sp$ states reduces both errors and also improves the central sections in Y and Lu. Transferring the LDA error in the free-atom $d\to p$ excitation energy to the metal as a local $d$ potential gives nearly the same agreement as the best potentials in separate scans for Y, Lu, and Gd. This agreement supports the scale of the correction but leaves its microscopic origin open. In Sc the same prescription gives a $d$ potential that is large enough to eliminate the observed $\eta$ orbit from the calculated surface.

The webbing sections of Y remain too small, and the L orbit of Lu disappears if the potential reaches 0.5~eV. In Yb no tested potential reproduces both the [0001] frequencies and the small basal-plane orbits. The measured areas constrain the relative band positions but do not distinguish a local orbital-dependent self-energy from one that also depends explicitly on $\mathbf k$.

In Pr the measured cyclotron mass of the 7.44~kT branch exceeds either candidate band mass by a factor of four or more. This enhancement is consistent with coupling of the conduction electrons to crystal-field excitations of the 4$f^2$ shell.

For fields along $[2\bar1\bar1 0]$ strong enough to align the moments, we predict a monotonic increase in the minority frequency through M from Tb to Tm. The trend persists with and without the $d$ potential.

\section*{Data availability}
The data supporting this work are available from the author upon reasonable request.

\begin{acknowledgments}
Work at Ames National Laboratory was supported by the U.S. Department of Energy, Office of Science, Basic Energy Sciences, Materials Sciences and Engineering Division. Ames National Laboratory is operated for the U.S. Department of Energy by Iowa State University under Contract No.~DE-AC02-07CH11358.
\end{acknowledgments}

\appendix
\section{Numerical checks}\label{app:checks}

\subsection{All-electron calculation for Y}

For the comparison with Elk, we generated a pair of scalar-relativistic and fully relativistic ultrasoft potentials with the Y configuration and radii of Table~\ref{tab:pp}, a local potential radius of 2.1~bohr, an augmentation matching radius of 1.0~bohr, and a second $d$ reference energy of 0.30~Ry. Both VISL calculations used the lattice parameters in Table~\ref{tab:pp} and the cutoffs and meshes in Sec.~\ref{sec:alpha}. In both codes, the $4s$ and $4p$ semicore states are in the valence.

In Elk we used a muffin-tin radius $R=2.75$~bohr. For $RK_{\max}=7$ the self-consistent mesh was $12\times12\times8$ with a Gaussian width of 0.003~Ha. A second calculation used $RK_{\max}=8$, a $16\times16\times10$ mesh, and a width of 0.0015~Ha. For each fixed potential we redetermined $\EF$ on the band mesh. We interpolated the third conduction band with periodic cubic splines, found the radial crossings in a $30^\circ$ sector about $\Gamma$--A, and integrated $k_F^2/2$ over the azimuth using 121 directions and hexagonal symmetry. The maximum occurs at $k_z=0$ and the minimum near $0.237(2\pi/c)$. Only the two trunk orbits are compared; they lie away from the zone face, where spin--orbit gaps complicate assigning the smaller orbits.

\begin{table}[tbp]
\caption{Unshifted Y for $\mathbf B\parallel[0001]$. Frequencies in kT. The first three rows vary only the band mesh. The fourth also changes the basis, self-consistent mesh and smearing. Elk and VISL (SR) are scalar relativistic. The next two VISL rows include spin--orbit coupling (SOC).}
\label{tab:elk}
\begin{ruledtabular}
\begin{tabular}{lccc}
Method & Band mesh & $\alpha$ & $\beta$ \\
\hline
Elk, $RK_{\max}=7$ & $36\times36\times20$ & 7.434 & 5.244 \\
 & $54\times54\times30$ & 7.434 & 5.244 \\
 & $72\times72\times40$ & 7.435 & 5.244 \\
Elk, $RK_{\max}=8$ & $36\times36\times20$ & 7.452 & 5.269 \\
VISL (SR) & $36\times36\times20$ & 7.449 & 5.272 \\
VISL (SOC) & $36\times36\times20$ & 7.440 & 5.268 \\
VISL (SOC), Table~\ref{tab:y} & $36\times36\times20$ & 7.439 & 5.267 \\
Experiment~\cite{mattocks78} & & 5.65 & 4.89 \\
\end{tabular}
\end{ruledtabular}
\end{table}

On the $36\times36\times20$ mesh, the scalar-relativistic VISL frequencies exceed the Elk values at $RK_{\max}=7$ by 16~T for $\alpha$ and 28~T for $\beta$ (Table~\ref{tab:elk}). At $RK_{\max}=8$ the differences (VISL minus Elk) are $-2.7$ and $+3.8$~T. Determining $\EF$ in both codes with the same Gaussian width of 0.0015~Ha at fixed eigenvalues gives differences of $-1.0$ and $+5.5$~T. On the $72\times72\times40$ Elk mesh, reducing the width from 0.003 to 0.0005~Ha changes both frequencies by less than 0.01~kT. In the paired VISL calculations, including spin--orbit coupling changes the $\alpha$ and $\beta$ frequencies by $-9.1$ and $-4.6$~T, respectively. These changes include the effect of replacing the scalar-relativistic projectors by fully relativistic ones. The resulting spin--orbit frequencies agree with those in Table~\ref{tab:y} to within about 1~T per orbit.

\subsection{Band mesh and orbit search}

For the trunk orbits of Y, the Elk frequencies change by less than 1~T between the $36\times36\times20$ and $72\times72\times40$ band meshes (Table~\ref{tab:elk}). Small orbits are more sensitive.

For hcp Yb with spin--orbit coupling, we repeated the non-self-consistent step on the $54\times54\times30$ mesh at $\alpha=0$ and 0.5~eV. On the $36\times36\times20$ mesh the electron count of the interpolated bands reproduces the tetrahedron Fermi energy within 0.1~meV; on the finer mesh $\EF$ moves by 0.5--1.2~meV. Going from the $36\times36\times20$ to the $54\times54\times30$ mesh changes orbits of 20--100~T by a median of 5~T (11\%) and at most 22\%, orbits of 100--300~T by a median of 8~T (5\%), and orbits of 0.3--1~kT by a median of 3~T (0.7\%). Some orbits below 20~T appear or disappear.

At $\alpha=0$ the four basal-plane orbits of 18--69~T in Sec.~\ref{sec:yb} are 3--7~T larger on the coarser mesh (32, 65, 21, and 73~T), and at $\alpha=0.5$~eV the [0001] orbits are 29, 61, 77, and 166~T instead of 22, 65, 78, and 161~T. Two basal-plane orbits of the coarser mesh at $\alpha=0.5$~eV, the 57~T H pocket along [10$\bar1$0] and a zone-2 orbit of 220--228~T, are absent on the finer mesh. The pressure slopes of the four [0001] orbits at $\alpha=0.5$~eV are $-0.80$, $+0.35$, $-1.00$, and $+0.65$~T/kbar on the coarser mesh, so the mesh changes them by up to 0.25~T/kbar but not their signs.

Halving the in-plane contour mesh to 0.006~\AA$^{-1}$ raises the Yb orbits on the $54\times54\times30$ bands by 1--2~T and removes a 22~T minimum near H for $\mathbf B\parallel[10\bar10]$, which we do not count. The small pockets of Gd and Tb were calculated on the $36\times36\times20$ mesh only and carry an uncertainty of several tesla.

\section{Fermi-surface atlas}\label{app:atlas}

\begin{figure*}[tbp]
\includegraphics[width=\textwidth]{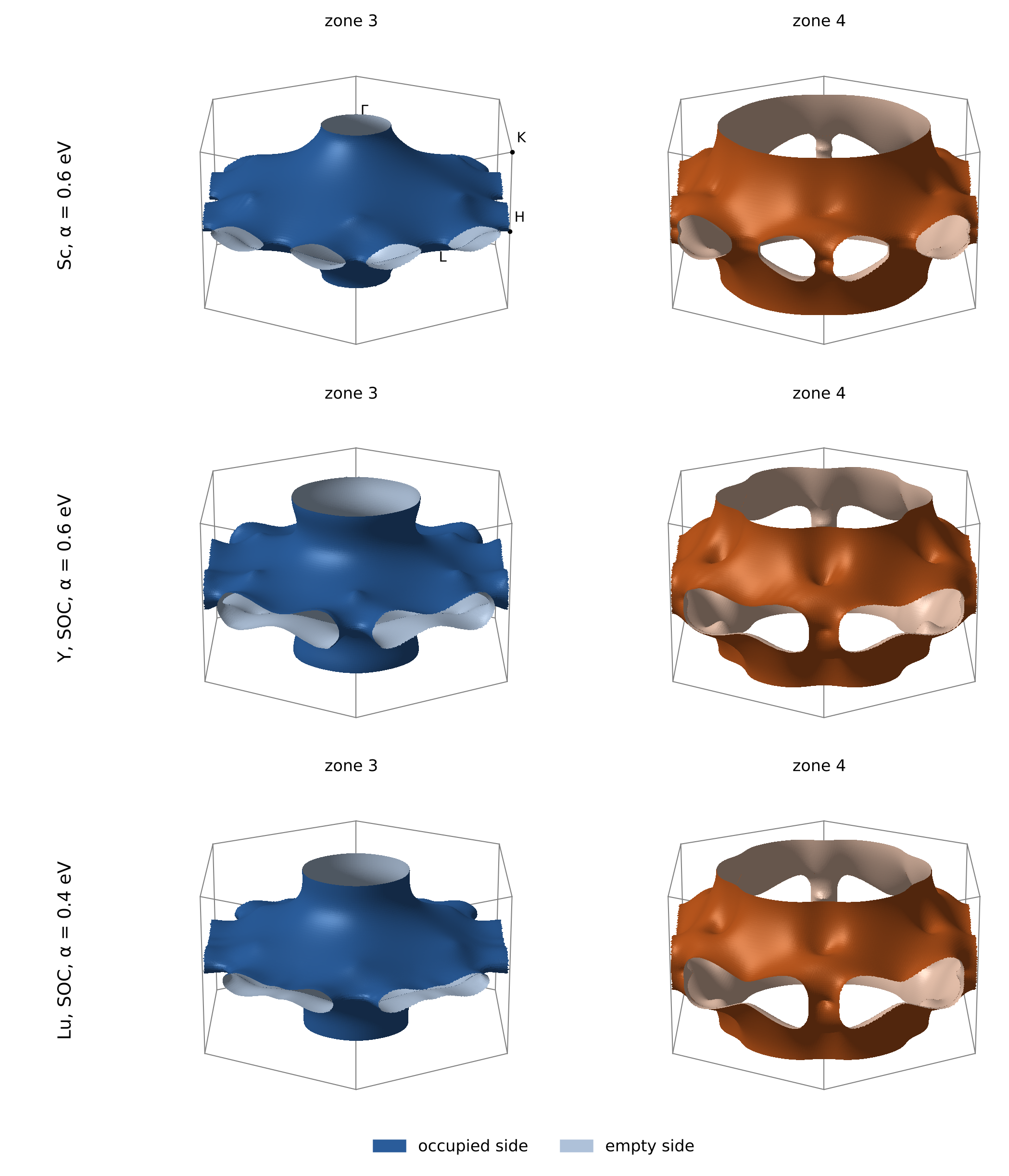}
\caption{Fermi surfaces of hcp Sc (scalar-relativistic, $\alpha=0.6$~eV), Y (spin--orbit coupling, $\alpha=0.6$~eV), and Lu (spin--orbit coupling, $\alpha=0.4$~eV), zones 3 and 4, in the A-centered zone. The symmetry points are marked in the first panel.}
\label{fig:atlas1}
\end{figure*}

\begin{figure*}[tbp]
\includegraphics[width=\textwidth]{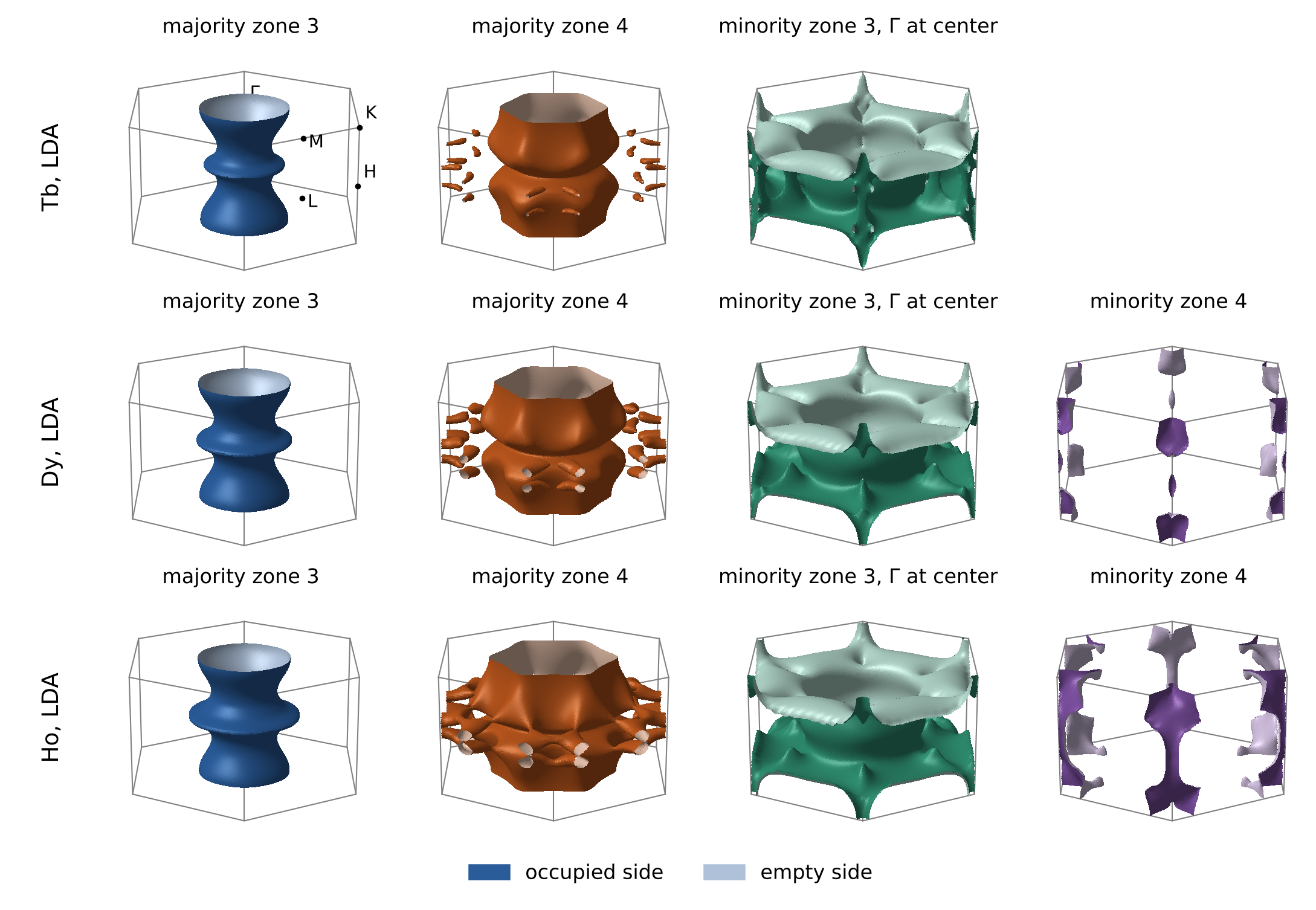}
\caption{Fermi surfaces of ferromagnetic hcp Tb, Dy, and Ho in collinear LDA with the 4$f$ spin density in the core: majority zones 3 and 4 and minority zones 3 and 4. The minority zone-3 sheet, which does not reach the A plane in these three metals, is drawn in the $\Gamma$-centered zone; its section at M gives the 5--7~kT orbits of Table~\ref{tab:dytm}.}
\label{fig:atlas2}
\end{figure*}

\begin{figure*}[tbp]
\includegraphics[width=\textwidth]{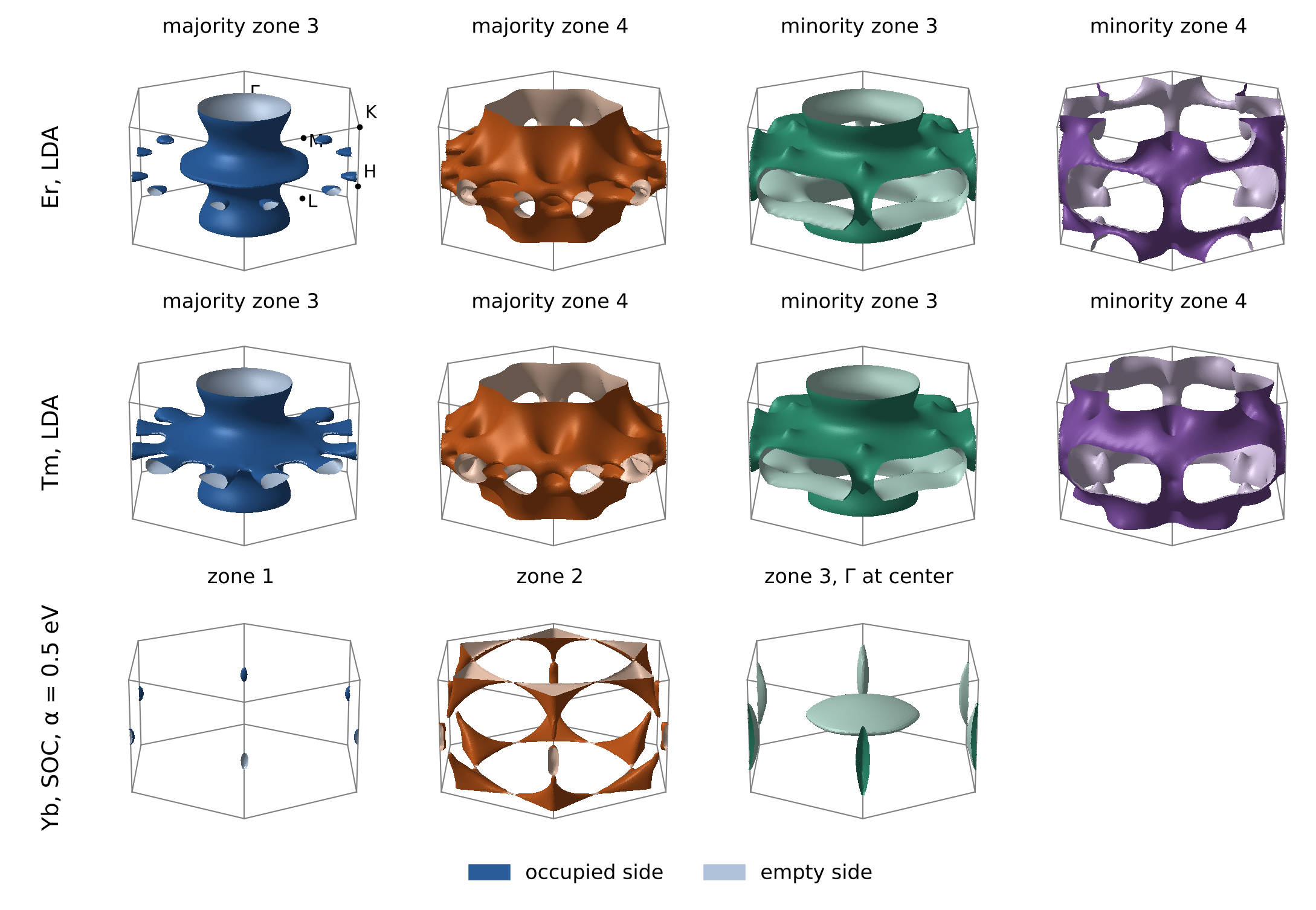}
\caption{Fermi surfaces of ferromagnetic hcp Er and Tm in collinear LDA (top and middle rows) and divalent hcp Yb with spin--orbit coupling and $\alpha=0.5$~eV (bottom row). In Yb, zone 1 contains small hole pockets at H, zone 2 forms a hole sheet, and zone 3 contains electron pockets at $\Gamma$ and K. The zone-3 panel for Yb is centered at $\Gamma$.}
\label{fig:atlas3}
\end{figure*}

\begin{figure*}[tbp]
\includegraphics[width=\textwidth]{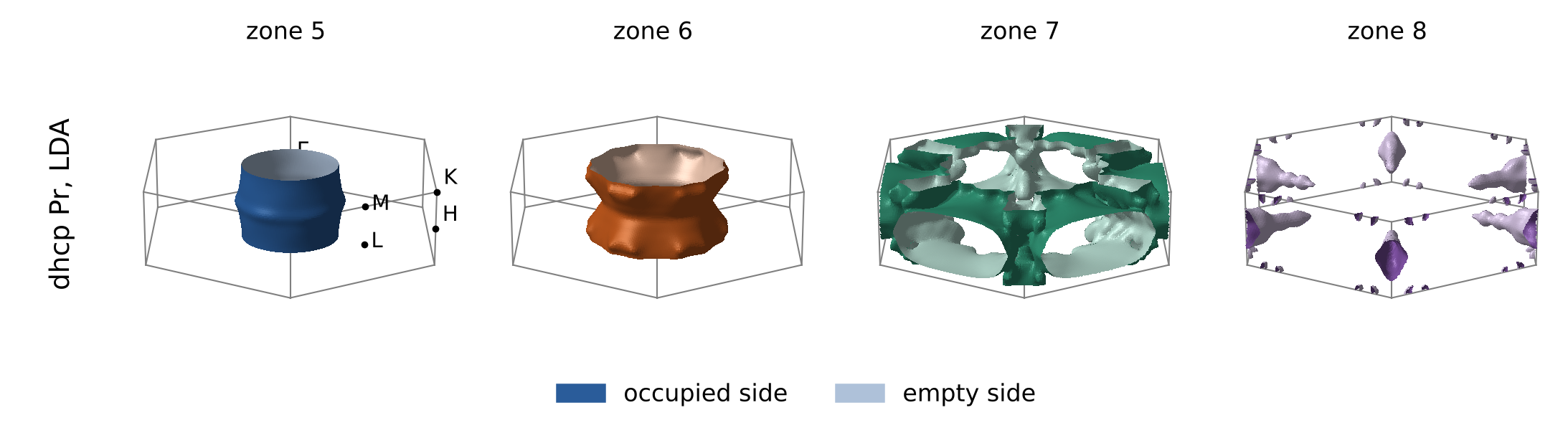}
\caption{Fermi surface of dhcp Pr in scalar-relativistic LDA with the 4$f^2$ shell in the core, zones 5--8 (four atoms per cell; the zone height is $2\pi/c$ with $c=11.83$~\AA).}
\label{fig:atlas4}
\end{figure*}

Figures~\ref{fig:atlas1}--\ref{fig:atlas4} show the calculated Fermi surfaces for the ten metals other than Gd, whose sheets are shown in Fig.~\ref{fig:fs3d}. Dark and light shading distinguish the occupied and empty sides of each sheet, respectively.

We interpolate each band that crosses $\EF$ with periodic cubic B-splines from the self-consistent mesh onto a Cartesian grid of 200 points across the zone. We construct the surface $E=\EF$ with the marching cubes algorithm and cut it at the zone boundary. Spin--orbit Kramers pairs are shown once. Zones are counted above the semicore $s$ and $p$ bands: the main trivalent hcp sheets lie in zones 3 and 4 (with additional majority pockets in zone 5 in Gd and Tb), those of Yb in zones 1--3, and those of dhcp Pr (four atoms) in zones 5--8. Unless marked otherwise, the zone is drawn with A at the center (the hexagonal prism shifted by $\pi/c$ along $k_z$), so that the hole trunk along $\Gamma$--A and the sections on the AHL face appear connected.

\end{document}